*To be submitted to MLST*

# ShapeNets: Physically Informed Image Analysis from Atomic Lattices to Ferroelectric Domains and Nanoparticles

Newsha Javanmardi[1],*, Kamyar Barakati[1], Munireach Nannory[3], Aidan Swanger[1,2], Aditya Raghavan[1], Surya Prakash Reddy Mandalreddy[1], Stephen Puplampu[3], Babita Babita[2], Catherine C. Bodinger[4], Christopher D. Lowe[4], Brandi M. Cossairt[4], and Sergei V. Kalinin[1,2],*

[1] Department of Materials Science and Engineering, University of Tennessee, Knoxville, TN 37996, USA

[2] Min H. Kao Department of Electrical Engineering and Computer Science, University of Tennessee, Knoxville, TN 37996, USA

[3] Department of Civil and Environmental Engineering, University of Tennessee, Knoxville, TN 37996, USA

[4] Department of Chemistry, University of Washington, Seattle, WA 98195, USA

* Corresponding authors: Newsha Javanmardi (njavanma@vols.utk.edu) and Sergei V. Kalinin (sergei2@utk.edu)

## Abstract

In many microscopy experiments, the geometry of the structure of interest is known before the first image is acquired. We introduce ShapeNets, neural networks that incorporate this knowledge into their first layer through analytical image filters. Training on simulated images teaches the network to combine the filter responses and, where appropriate, adjust the filter geometry within physical bounds. We develop this approach for mapping polar displacements and periodic ordering in atomically resolved images of samarium-doped bismuth ferrite. Filters that span several unit cells distinguish period doubling from four-cell modulations and reveal how the two vary with composition. In graphene, filters built from carbon rings identify candidate atomic defects and measure local orientation and deformation as holes grow under the electron beam. The fitted rings also provide estimates of atomic positions. We further illustrate the approach by measuring stripe geometry and identifying triangular features in piezoresponse force microscopy images of ferroelectric domains, and by determining projected nanoparticle shape, size, and orientation in electron micrographs. We discuss how calibrated descriptors could be used as state variables and inputs to rewards for guiding experiments.

**Keywords:** analytical filters; interpretable neural networks; microscopy; lattice ordering; ferroelectric domains; autonomous experiments.

# 1 Introduction

Imaging is one of the fundamental tools of the physical sciences, spanning disciplines from condensed-matter physics and materials science to chemistry and biology. Its role is shifting from post hoc analysis to the control of experiments in real time. A decade ago, machine-learning analysis of big, deep, and smart imaging data was proposed as a route from large volumes of microscopy data to physical insight and materials design [1, 2]. Since then, attention has shifted toward data and analysis infrastructure in which images inform the next measurement [3], and toward automated and autonomous experiments [4]. In scanning probe microscopy, neural networks now assess image and probe quality and recondition the tip without human supervision [5, 6], locate individual molecules and image each of them at high resolution without user intervention [7], recognize and classify adsorbed molecules [8, 9], perform site-specific atomic-scale measurements at room temperature [10], and guide the manipulation of single molecules and atoms [11, 12]. Pattern recognition during scanning has been used to locate ferroelectric domain walls and grain boundaries for additional probing [13], to select domain walls for real-time spectroscopy [14], and to direct transport measurements to individual grain boundaries in hybrid perovskites [15]. In electron and X-ray microscopy, sparse feature detection drives automated STEM [16], neural networks select which regions to scan in autonomous X-ray microscopy [17], deep networks identify atomic species, local structures, and defects [18–20], and autonomous STEM experiments use evolving measurements to choose informative locations [21]. In fluorescence microscopy, a network trained to recognize the onset of specific biological events switches the acquisition mode as these events occur [22]. In all these cases, image interpretation has become part of the experiment itself.

The target of image analysis is inseparable from the experimental objective. In analysis after acquisition, the goal is usually exploratory: we ask broadly what is present in an image, which phases, defects, or textures occur, and how they are distributed. During an active or autonomous experiment, the analysis must answer a more specific question that guides the next action: where a polar distortion gives way to a periodically modulated phase, which ferroelectric order parameter or domain orientation is present, whether a written stripe has reached the intended orientation or width, or whether the shape and size distribution of nanoparticles has changed. The useful output is then a physical descriptor that can be compared with the experimental goal and inform real-time instrument actions.

Rapid image interpretation is therefore a workflow-development problem as much as a prediction problem. Ultimately, the goal is to define the state variables of the experiment in real time, i.e. extract from each new image a compact set of quantities on which decisions about the progress of the experiment can be based. Constructing these variables involves the whole analysis chain, including image preconditioning such as drift, distortion, and background correction, scale and orientation calibration, registration, feature detection, descriptor calculation, and statistical aggregation. Errors and parameter choices at each step propagate into the final descriptor, so optimizing a predictor in isolation does not guarantee a reliable state variable. The analysis must also keep pace with acquisition, remain robust to changes in imaging conditions, and be transparent enough that its outputs can be checked against the intended physical measurement.

This strongly suggests an opportunity to build physical inductive biases, aligned with the goal of the experiment, directly into the image representation. Much of the relevant geometry of interest is known before the experiment begins. For example, atomic columns have a characteristic width and arrangement, a modulated phase has a known set of wavevectors, ferroelectric stripes have a direction and repeat distance, and a particle has edges and an outline. Microscopy analyses commonly use one of two approaches. The first uses general-purpose architectures, such as U-Nets [23], residual networks [24], or foundation models of the Segment Anything type [25, 26], whose filters are learned without explicit physical constraints. The second trains specialized networks for a particular dataset or task, such as atom finding or local structure identification in a given material [18, 19]. In these approaches, labels can specify the target without imposing its geometry on the filters. A model trained for one dataset may need new calibration, training data, or labels when the material or imaging conditions change. Analytical filters let the experimenter specify the expected geometry explicitly. They express the expected geometry through a small set of interpretable parameters; a network then learns how to combine their responses and, where appropriate, adjusts the filter geometry itself. Structured receptive-field networks [27] and Gabor-based networks, in which convolutional weights are modulated by Gabor functions or the Gabor parameters themselves are learned [28, 29], provide precedents for this approach.

We use the term ShapeNet for a task-specific analytical filter bank coupled to a learned predictor. The bank may be fixed after calibration or trained within physical bounds. The physical quantity to be measured determines the filter geometry, the simulated training targets, and the tests of measurement accuracy. This construction has a conceptual connection to Kolmogorov–Arnold networks (KANs) [30]. A conventional multilayer perceptron places fixed activation functions on its nodes and learns linear weights between them. A KAN instead places learnable one-dimensional functions on its edges, so that each connection is described by a function family whose parameters can be inspected and, in favorable cases, replaced by a symbolic expression. ShapeNets apply a similar idea to the first stage of an image-analysis network. Instead of learning every pixel of every convolution kernel, the network learns the parameters of analytical spatial functions such as the width of an atomic column, the spacing of a lattice, the period and direction of a stripe, or the side length of a polygon. In both cases, the representation is specified at the level of a function family rather than through unrestricted weights, which can reduce the number of free parameters and makes the learned quantities interpretable. ShapeNet filters act on spatial neighborhoods rather than scalar inputs, and their sensitivity to the intended structures must be checked against the data, as described in Section 3.3.

We first ask how the displacements of two atomic sublattices combine to produce polar and periodically ordered regions in samarium-doped bismuth ferrite (BFO). We then turn to graphene, where the connectivity of neighboring rings can change even as the surrounding lattice deforms. Here the same local geometry that defines a filter also lets us reconstruct atomic sites from the network output. Our third example concerns ferroelectric domains imaged by piezoresponse force microscopy (PFM). We measure the direction and width of written stripes and examine triangular features in the domain pattern. Finally, we use particle outlines to determine which dimensions and orientations can be assigned to nanoparticles in electron micrographs. We close by considering how these descriptors could guide an experiment.

## 2 Prior work

Three lines of work are relevant: analytical filters with prescribed settings, workflows whose settings are optimized for a measurement objective, and structured filters trained within neural networks. Their differences matter in microscopy because a visually plausible response need not be a calibrated structural measurement.

### 2.1 Fixed filters

Fixed filters encode a chosen scale, shape, symmetry, or direction. Gaussian derivatives and Laplacian-of-Gaussian (LoG) operators connect contrast changes to local structure [31], and scale-selection methods identify features over a range of sizes [32]. Steerable filters synthesize directional responses from a compact basis [33], and wavelet scattering extends this idea to cascaded, predefined multiscale representations [34]. Gabor filters combine an oscillation with a spatial envelope, which makes them natural probes of lattice fringes and striped textures. In each case, the filter is a hypothesis about what the structure of interest looks like, written down before the analysis begins.

Microscopy has relied on such filters for decades. Geometric phase analysis isolates a Bragg reflection with a Fourier-space mask and converts the phase of the filtered image into maps of lattice displacement and strain [35]. Moving-window local Fourier transforms combined with machine learning map spatially varying crystalline order [36], and two-dimensional Gaussian fitting provides a direct route from image intensity to atomic-column positions and shapes, as implemented in Atomap [37]. These tools remain the workhorses of quantitative STEM and SPM analysis because their parameters have direct physical meaning.

The limitation of fixed filters is that the filter equation does not by itself provide a material interpretation. A response at a Fourier frequency is not a crystallinity label, a Gabor orientation is not an independently calibrated crystal orientation, and a strong LoG response is not necessarily an atom. Furthermore, the scale, orientation, and threshold of each filter must be chosen by hand and related to the image and specimen, and a fixed bank can fail simply because its size or frequency coverage excludes the relevant structures. Comparisons with learned filters should therefore use a calibrated fixed bank that contains the same intended motifs, rather than an arbitrarily narrow or poorly tuned alternative.

## 2.2 Optimized image-analysis workflows

Filter settings can also be optimized without training a neural network. Automatic scale selection [32] and prototype-configured COSFIRE filters [38, 39] choose elementary responses and their spatial arrangement from the image itself or from a single example. More generally, an entire image-analysis pipeline can be treated as a sequence of operations whose types and parameters are optimized against an objective. Symbolic regression provides a related example: PySR combines an evolutionary search over the combinatorial space of expressions with continuous optimization of their constants [40].

Inspired by this combination of combinatorial and continuous search, Kalinin, Barakati, and coworkers proposed reward-driven image-analysis workflows for microscopy [41–44]. Candidate workflows are assembled combinatorially from a library of classical operations, such as filters, thresholds, and morphological steps, and are optimized both over the choice of operations and over their parameters, using a physics-based reward instead of manually labelled pixels. The approach was first used to configure a LoG-based workflow for atom finding in partially disordered STEM images [41], and then extended to phases and ferroic variants in atomically resolved Sm-doped $BiFeO_3$ [42] and to unsupervised segmentation during automated STEM experiments [43]. Because the reward encodes physical constraints, these workflows work well when the expected structure is clear but exhaustive annotations are impractical.

These workflows set an important baseline for ShapeNets: a physically constrained, optimized classical pipeline can already provide interpretable measurements. Their limitations are that the operator library is fixed in advance, the search cost grows quickly with the number of operations, and the optimization may need to be repeated when the imaging conditions change. The relevant question for ShapeNets is therefore whether learning a reusable filter-to-descriptor mapping improves the repeated analysis task once the cost of calibration and training is included.

## 2.3 Structured filters within neural networks

Neural networks can also be given structured filters. Instead of learning every kernel pixel independently, a network can learn the coefficients of a prescribed basis, as in structured receptive fields [27] and decomposed convolutional filters [45], or the parameters of an analytical function. Conceptually, this replaces a combinatorial search over sequences of analysis operations with a bank of filters applied in parallel: training optimizes their parameters and the weights that combine their responses. Luan and colleagues modulated ordinary convolutional weights with Gabor patterns [28], whereas GaborNet learns the wavelength, orientation, and envelope of analytical Gabor filters directly [29]. Gaussian-derivative layers learn the scale of differential filters [46]; box convolutions [47] and spatially adaptive filter units [48] learn box geometry and unit displacements, respectively; geometric-operator networks use predefined operator families [49, 50]; and morphological networks replace convolution with learnable nonlinear operators [51]. These designs differ mainly in what is allowed to change: basis coefficients, filter geometry, spatial support, or free weights shaped by a fixed template.

The microscopy studies below illustrate the use of unconstrained networks for atomic localization and structure recognition. Training on simulated images has enabled robust atomic localization [52], and learned representations have been used for defect recognition in quasi-periodic images [53] and for discovering atomic motifs and their hierarchies [54]. Analyses of what such networks actually learn show that their features depend strongly on the imaging conditions and on the composition of the training set, which makes transfer from simulations to experiments a central concern [55].

We use structured filters to represent material-specific geometry, alongside the physical information encoded in the simulator and labels. The filter shapes and parameter bounds encode the expected structures. A conventional network architecture follows the bank, and the filter parameters and network weights can be trained together; for a calibrated fixed bank, only the predictor is optimized. The task determines the structure of the output head, which can perform classification, regression of continuous descriptors, segmentation, or object detection. The physical target therefore determines the bank, simulated labels define the readout, and separate calibration tests establish which experimental structures the bank can resolve.

## 3 General formulation of ShapeNets

Configuring a ShapeNet requires two choices: the input filter bank and the outputs that define the machine-learning task. The filters respond to the expected spatial structures such as atomic profiles, sublattice arrangements, periodic modulations, or object outlines, and impose physical biases through their functional forms and allowed parameter ranges. The outputs specify what the network should infer from those responses: for example, a local displacement, an object class, a segmentation mask, or a stripe direction. We then generate simulated images with known target values and train the predictor, together with any adjustable filter parameters. These choices follow the same construction across applications (Figure 1). The formulation below is general; Section 4 specifies it for the two sublattices and ordering modes of BFO.

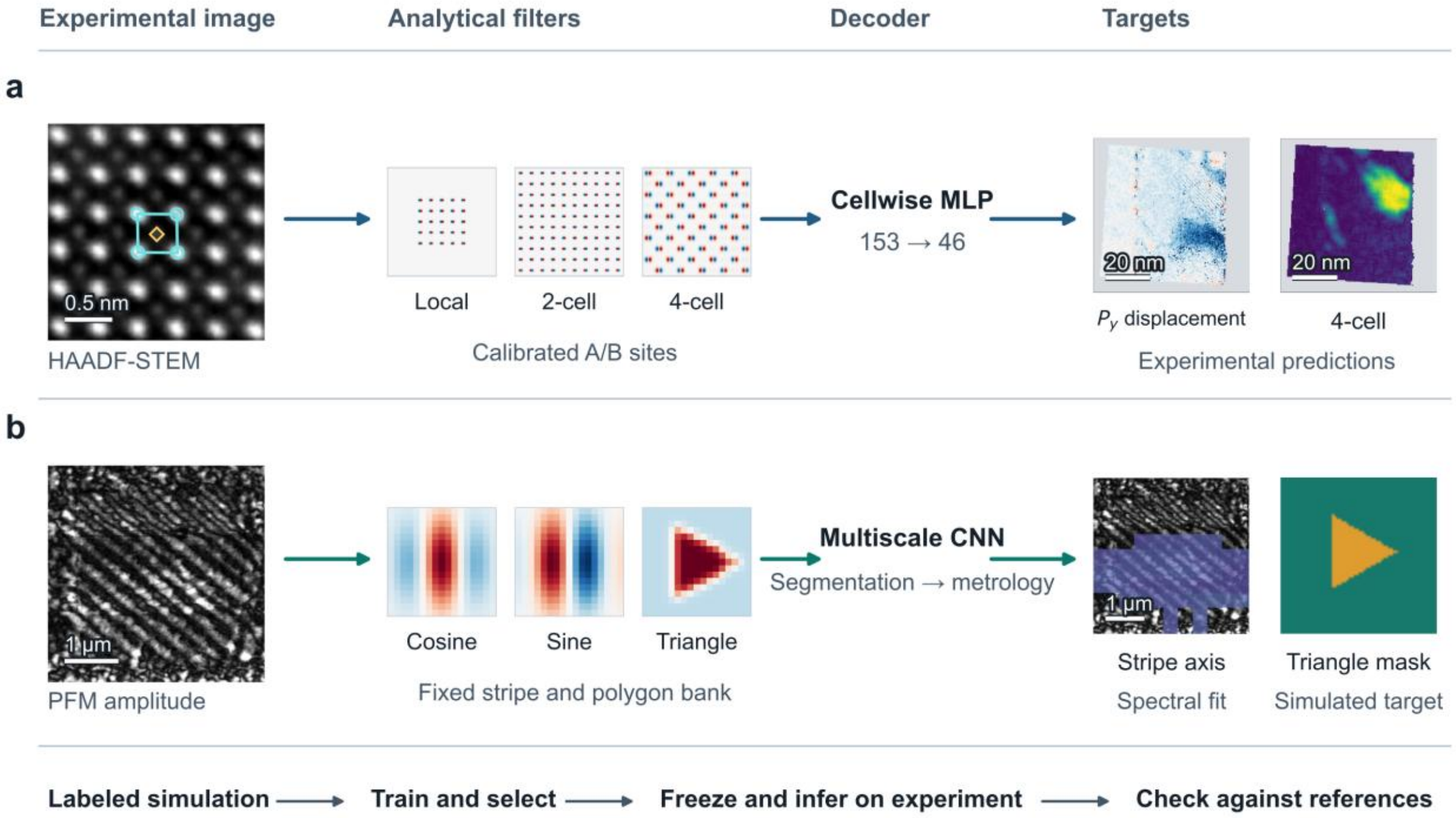

**Figure 1.** Image-to-target workflows for atomic and domain ShapeNets. (a) Parent-cell calibration of Sm-doped $BiFeO_3$ HAADF-STEM images sets the sublattice frame for local, half-order and quarter-order templates; a cellwise decoder predicts projected displacement and ordering coefficients. (b) In the amplitude survey (Section S3), fixed stripe quadratures and polygon templates feed a multiscale CNN that segments PFM contrast. Spectral/profile and contour routines then measure stripe axes, band widths and triangle geometry. The stripe-axis overlay is a measured experimental output; the triangle mask illustrates an exact simulated target. The phase-based model in Figure 5 predicts stripe geometry directly. Both PFM models use simulated labels for training and model selection.

### 3.1 Analytical operators and physical descriptors

Let $I$ be the image and $C$ its geometric calibration. A sampling operator extracts a neighborhood $X_r = T_r(I; C)$ at position $r$. The normalized filter $K_k$ has parameters $\theta_k$, and the predictor $f_w$ combines the filter responses into a descriptor $\hat{d}$:

$$z_k(r) = \langle X_r, K_k(\theta_k) \rangle \tag{1a}$$

$$\hat{d}(r) = f_w(z_1, \ldots, z_K) \tag{1b}$$

When the filters slide across the image, their responses form spatial maps; when they are applied to a registered atomic neighborhood or to an isolated object, they form a descriptor vector. The predictor may be a multilayer perceptron or a convolutional decoder. The predictor can also receive image intensity alongside the analytical responses. The analytical bank defines which spatial measurements are available; the predictor learns how those measurements relate to the target.

The bank can contain spot profiles, Gaussian derivatives, localized oscillations, smooth polygon edges, atomic pairs, or lattice patches. One useful construction is a sum of elementary profiles at positions tied to a geometric model:

$$K_k(r; \theta_k) = \sum_j a_{kj}(\theta_k) \, \varphi_k(r - r_{kj}(\theta_k); \beta_k) \tag{2}$$

The coefficients $a_{kj}$ set the signs and modulation phases; positions $r_{kj}$ specify the shape;

and $\beta_k$ controls the elementary profile $\varphi_k$. Shared parameters can preserve a lattice spacing or tie the opposite sides of a rectangle.

This construction covers both single-site and multi-site templates. A single site gives an atom-finding filter, but several tied sites placed on a lattice give a filter that responds to a whole unit cell. Assigning alternating or phase-shifted signs to the sites makes the same filter sensitive to period doubling or quadrupling along a chosen direction, and removing or displacing selected sites produces templates for specific crystallographic defects, such as vacancies, missing rows, or antiphase boundaries. A linear multi-lobe filter only measures a weighted sum of contrast; deciding whether all three sides of a triangle are present, or whether several responses belong to one object, is left to the decoder.

### 3.2 Training with controlled structural variability

For simulated image–descriptor pairs, the bank parameters $\theta$ and predictor weights $w$ are trained against known labels. If calibration fixes the bank, only $w$ is optimized. A general training objective is

$$(\theta^*, w^*) = \arg\min_{\theta,w} \left[\frac{1}{N} \sum_{n=1}^{N} \ell(\hat{d}_n, d_n) + \lambda \mathrm{R}(\theta, w)\right] \tag{3}$$

The loss $\ell$ measures error in the target descriptor. Parameter bounds and, where used, the regularizer $R$ keep the filters within the intended physical range. Simulation varies structural parameters separately from noise, blur, contrast, scan distortion, and background. Target descriptors are computed from the transformed object geometry, so they describe the rendered image rather than only the generator’s initial settings.

Experimental images supply unlabeled priors such as lattice spacing, column width, stripe period, or noise level. Experimental reference labels must remain outside training and model selection when they are used to test transfer. We retain separate training, validation, and test splits, and state any experimental information used during development. The BFO, graphene and nanoparticle models use simulated target labels throughout; the PFM models use synthetic geometry labels, and Section S3 states where experimental images informed their development.

### 3.3 Choosing and checking the physical priors

The filters are where prior physical knowledge about the system enters the model. This knowledge can take several forms. It can be geometric: the lattice parameters and symmetry of a crystal, the width and shape of an atomic column, the period and orientation of a domain pattern, or the outline of a particle. It can describe the expected structural variants: which sublattice moves, which superlattice wavevectors can appear, or which defect configurations are plausible. It can also bound the expected variation: how far a lattice spacing may deviate from its nominal value, which range of particle sizes or stripe periods is physically reasonable, and which orientations are allowed. In practice, we first estimate characteristic scales from the raw images, using lattice peaks and atomic profiles for the atomic cases, and stripe periods or object outlines for the mesoscopic cases. These estimates set the initial filters and the range sampled by the simulator, and training can then adjust the permitted parameters within those bounds. Because the parameters describe physical geometry, this calibration can be repeated whenever the imaging conditions change.

By construction, a ShapeNet has a fairly rigid input layer: its filter families and their allowed variations are specified in advance. The first check is therefore whether the configured bank is sensitive to the physical state variables of interest. This requires two problem-specific checks. First, does the bank respond to the spatial frequencies and shapes that are present in the experimental images? Second, does a change in the quantity we want to measure, such as a displacement of one sublattice, produce a change in the filter responses that the decoder can detect?

The two answers can differ. A bank can match the Fourier spectrum of an image and still be blind to the displacement of a particular sublattice, and a uniform internal displacement can change the unit-cell motif without producing any new Fourier satellite. We therefore test such displacements directly and report the structures that the bank represents poorly. Finally, we compare the predicted descriptors with known values. A learned filter angle or width describes the filter, not the sample, and is not by itself a spatial measurement.

## 4 Polar displacements and periodic ordering in samarium-doped bismuth ferrite

Polar and antipolar structures coexist near the morphotropic phase boundary of Sm-doped $BiFeO_3$ [56, 57]. X-ray diffraction from Sm-modified bismuth ferrite superlattices also shows quarter-order reflections [57]. Here we use a ShapeNet to ask whether the corresponding four-cell modulations occur within a single field of view and how they relate to the local polar displacement. We address this question using the scanning transmission electron microscopy (STEM) images and unit-cell parameters deposited by Ghosh and colleagues [58]. Earlier analyses of this composition series examined the predictability of local properties [59], causal relationships among order parameters [60], polarization mapping [61], and the identification of ferroic variants [42]. We extend the analysis by measuring two- and four-cell modulations on each sublattice. We use the images to calibrate the lattice and reserve the deposited displacements for evaluation.

### 4.1 Physical target and experimental data

The target is a set of local displacements and coherent modulation amplitudes measured in the parent-lattice frame. For an image cell enclosed by four bright A-site columns and containing a B-site column, the polar displacement proxy is

$$P_i = \frac{1}{4} \sum_{a \in C_{\mathrm{i}}} r_{A,a} - r_{B,i} \tag{4}$$

Here $P$ is a projected displacement, used as a polarization proxy. It is not an absolute electric polarization. The outputs also include a uniform displacement and half- and quarter-order coefficients for $P$ and the A and B sublattices separately. The separation matters: averaging four A-site corners can cancel an alternating A-site displacement even when the atomic arrangement is strongly modulated. Deposited $P_{xy}$ values provide a displacement reference. We fit the same ordering modes to the reference and predicted displacement fields. This comparison tests whether the network recovers the spatial modulation in the reference. It cannot independently establish the phase of the material.

### 4.2 Filter design and calibration

Figure 2 shows how we choose the filters for a given image. We first estimate the parent lattice spacing and orientation from the Fourier transform. In real space, the four bright A-site corners and the weaker B-site column at the center identify the unit cell and resolve ambiguities in indexing. We then resample each neighborhood in this lattice frame. Satellite peaks at fractional offsets from the parent reflections suggest which repeat distances to include in the bank. The lower panels show how training changes representative filters for local displacement, period doubling and four-cell order.

The analytical kernels sum Gaussian column profiles and their derivatives at geometrically tied lattice sites. Local B-site responses encode intensity and displacement, A-registration responses anchor the surrounding cell geometry, A-site half-order responses measure alternating displacement, and A/B quarter-order responses resolve the two diagonal four-cell patterns. Quarter-order filters include sine and cosine quadratures, so amplitude need not depend on the arbitrary modulation origin. The learned quantities are shared widths, aspect ratios, lattice geometry, and small wavevector corrections. The individual kernel pixels are not free parameters.

The bank responds to the half- and quarter-order displacements we imposed in the simulations. Its response to other components visible in the experimental Fourier spectra is less uniform. The trained bank passes the displacement test for 18 of the 22 candidate components that meet the frequency criterion (Section S1.2). We test uniform displacements separately, since they can leave the lattice periodicity unchanged.

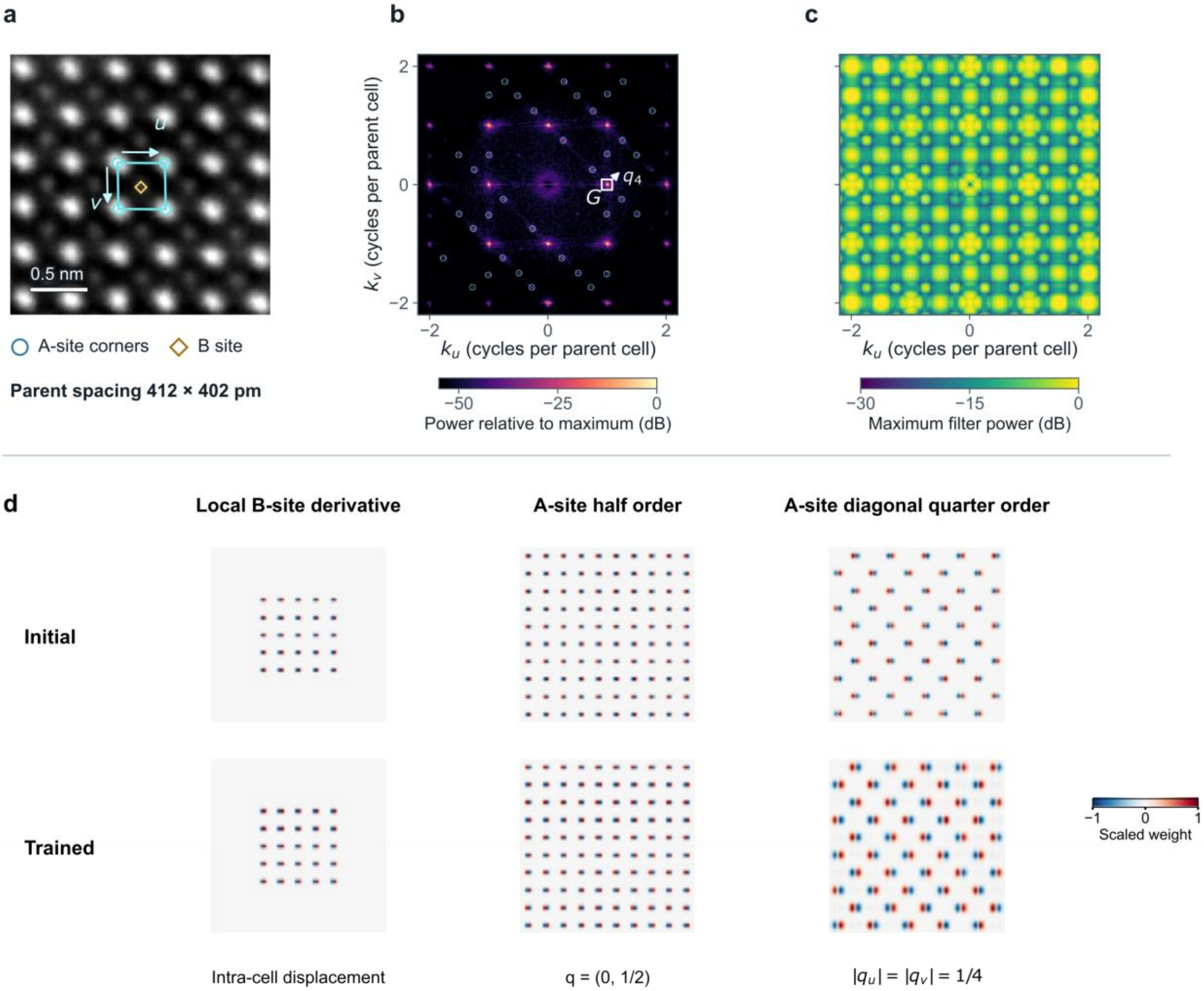

**Figure 2.** Calibration and analytical templates for the 13% Sm-doped field. (a) Raw HAADF-STEM crop with four A-site corners, the enclosed B-site peak, and direct-lattice axes. The 412 × 402 pm spacings are the initial image-only calibration. (b) Observed FFT with parent reflection G and a nominal diagonal quarter-order offset $q_4$. (c) Maximum normalized frequency response across the initial 153-filter bank. Audit rings mark detected peaks at or above −6 dB in teal and below that threshold in red. Frequency coverage is distinct from displacement sensitivity. (d) Initial/trained examples for B-local displacement, A-site half-order, and A-site diagonal quarter-order kernels. The 120 × 120-pixel kernels are each normalized by their own maximum absolute displayed weight. Full information is provided in Supplementary Section S1.2.

### 4.3 Training and evaluation

We generated lattices with independently varied uniform displacement, alternating displacements of the A and B sites, and diagonal four-cell modulations. We varied the positions of boundaries and the imaging conditions, then calculated the targets from the transformed coordinates. Training and model selection used only simulated images. Figure S2 shows the network and two examples in which similar atomic contrast arises from different displacement sequences.

To test what the extended filters contribute, we compared the 153-filter bank with an 87-filter bank containing only local and registration filters. The extended bank reduced the error in the ordering amplitudes, although the smaller bank estimated uniform displacement more accurately on simulations. We fixed both models before evaluating them at every unit cell with sufficient image support (Section S1.3).

## 4.4 Experimental findings

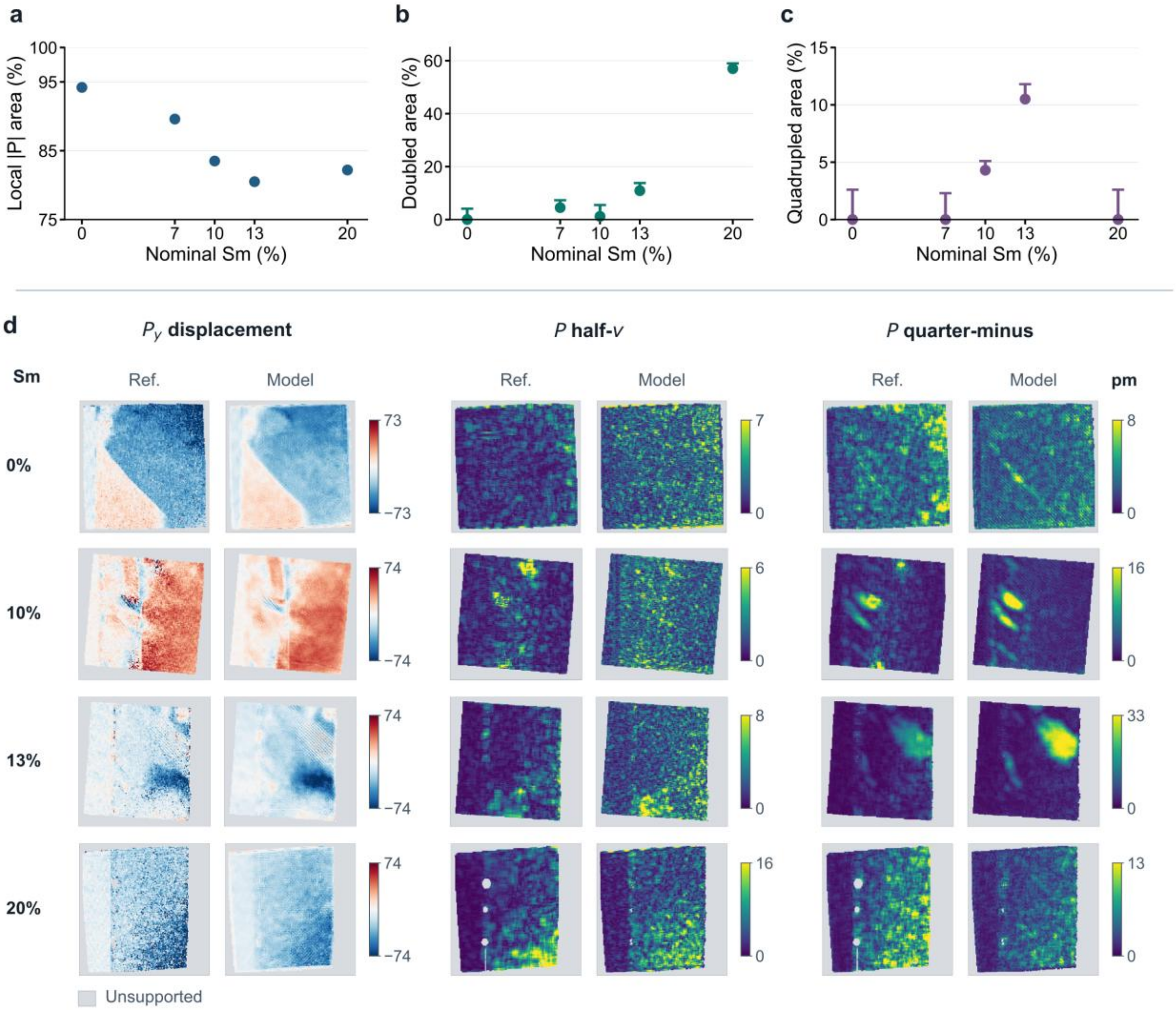

**Figure 3.** Polar displacement and ordering in Sm-doped $BiFeO_3$. (a–c) Mean area above 10 pm for local displacement, period doubling and four-cell modulation at each composition. Each panel has its own vertical scale. Upper caps indicate the additional area that could exceed the threshold because of color saturation. The three areas can overlap. (d) Reference and predicted maps of the vertical displacement $P_\gamma$, the half-order amplitude along v and the diagonal quarter-minus amplitude at four Sm concentrations. Each pair shares a scale in picometers. Gray marks cells with insufficient support. Section S1.4 describes how the areas were estimated.

The upper right of the 13% Sm field in Figure 3(d) contains a region with the diagonal quarter-order modulation, which repeats every four cells along either parent axis. The network places the quarter-minus modulation in the same region as the fit to the deposited displacement vectors, although it overestimates the amplitude. The other 13% Sm field shows the opposite diagonal variant (Figure S4). Across the series, the network reproduces the broad variation in polar displacement and smooths some of the finer structure.

The predicted sublattice maps reveal an additional feature. At 20% Sm the A sites show extensive period doubling along v (see Figure 3(b) for the combined area), much of which cancels when the four corner positions are averaged in equation (4). At 13% Sm the strongest A-site doubling and four-cell signals occupy different parts of the image (Figure S4). The deposited displacement vectors allow us to test the modulation of P directly. The separate A- and B-site assignments remain predictions because this dataset lacks independent ordering labels for each sublattice.

Why does the local polar signal remain large where the period-doubled signal is strong? In a sequence of alternating displacements $+p$ and $-p$, the mean vector vanishes over two cells, but each cell has the same displacement magnitude $|p|$. A cell can therefore contribute to both area estimates in Figure 3(a, b). The doubled response covers the most area at 20% Sm, whereas the four-cell response is strongest at intermediate compositions. The plots describe the extent of each response above a common threshold. They cannot be added to obtain phase fractions.

## 5 Ring topology and local deformation in graphene

As a second example, we apply ShapeNets to the atomic structure of disordered graphene. Under the electron beam, the graphene lattice develops structural defects and loses atoms. We focus on one of ten STEM movies in an open dataset of graphene recorded at 100 kV by Dyck and made available in Python format by Ziatdinov [62].

One established approach is to locate the atoms first [18, 19]. Ziatdinov and co-workers used atomic positions and local bonding environments to build a library of graphene defects [63] and to track changes in the coordination of Si impurities under the beam [64]. The AtomAI framework provides tools for extracting atomic coordinates and species from images and using them in subsequent graph analysis [65]. Cycle analysis of the graph formed by located column positions can detect and classify defects in atomic-resolution STEM images [66], and ensemble networks running on an operating microscope have identified topological defects in graphene as the beam created them [67]. This route is particularly useful when the identity of a specific bond matters. A missed atom at the edge of a hole, however, can change several rings in the inferred graph.

A direct classifier could instead assign a label to each complete defect configuration. An exhaustive training library soon becomes impractical as the number of vacancies, possible chemical substitutions, edge terminations and neighboring defects grows. We choose a smaller unit of description. A complex defect can contain several familiar rings, and the same ring can occur in many chemical environments. We therefore build filters for the rings and a common neighboring pair, allowing each to deform. This choice limits the topologies we can name while leaving their spatial arrangement open.

### 5.1 Filters for individual rings and shared edges

A carbon site in ideal graphene belongs to three hexagons. A filter centered on that site alone cannot tell which of the surrounding rings has changed. We center the single-ring filters on the polygon instead, so that the response depends on the full arrangement of vertices and the contrast between neighboring sites.

We used four families of single rings, with $n$ = 5, 6, 7 or 8 vertices, and a fifth family representing a pentagon and a heptagon sharing an edge. For a nominal carbon–carbon distance $d$, consecutive vertices of an ideal ring subtend an angle of $2\pi/n$. The chord length fixes the radius $R_n$ and hence the reference coordinates

$$R_n = \frac{d}{2\sin(\pi/n)}, \qquad \alpha_j = \frac{(2j+1)\pi}{n}, \qquad \mathbf{v}_j = R_n\left(\cos\alpha_j, \sin\alpha_j\right)^T. \tag{5}$$

Here j runs from 0 to n − 1. Training can move each vertex radially and angularly within bounds. Moving one vertex changes the two adjacent bond lengths and shifts the corresponding midpoints. The order of the vertices around the ring is preserved.

To convert these coordinates into a signed image filter, we place a bright-centered Laplacian of a Gaussian at each vertex $v$ and a second profile at each bond midpoint $m$. With atomic width $\sigma_a$, midpoint width $\sigma_b$ and relative midpoint weight $g$, the profile and composite kernel are

$$L_\sigma(x) = \left(1 - \frac{\|x\|^2}{2\sigma^2}\right) \exp\left(-\frac{\|x\|^2}{2\sigma^2}\right), \tag{6a}$$

$$K(x) = \sum_v L_{\sigma_a}(x - v) + g \sum_m L_{\sigma_b}(x - m). \tag{6b}$$

The central lobe rewards a bright atomic column at the expected position. Its negative surround reduces the response to a broad intensity maximum spanning several sites. The midpoint term lets the detector respond to the contrast between neighboring columns. Its weight can approach zero when the vertices alone carry the relevant information.

For the 5–7 filter, we place one edge of each polygon on the same segment, orient the two interiors on opposite sides and count the shared endpoints and midpoint once. The resulting filter samples ten atomic sites and eleven bond midpoints. Two independent ring responses can be large at nearby positions. The paired filter additionally tests whether their relative positions are compatible with a common edge.

## 5.2 Rotated filters and local deformation

We generate rotated copies from one set of geometric parameters for each family. Let hθ denote the kernel in equation (6b) sampled at orientation θ on a 19 × 19 grid Ω. We remove its spatial mean and normalize its Euclidean norm before correlating it with the pooled structural image Is at position x.

$$K_\theta = \frac{h_\theta - \overline{h_\theta}}{\|h_\theta - \overline{h_\theta}\|_2}, \qquad r_\theta(\mathbf{x}) = \sum_{\mathbf{u} \in \Omega} K_\theta(\mathbf{u}) I_s(\mathbf{x} + \mathbf{u}). \tag{7}$$

A spatially constant intensity gives zero response wherever the kernel lies inside the image. The intensity itself remains available to the decoder through two additional input channels. This distinction is important at a hole. Weak atomic contrast can arise in both vacuum and poorly resolved carbon, whereas their mean intensities usually differ.

Six views sample one nominal symmetry period of each polygon. The directed 5–7 pair has distinguishable ends and requires a full turn, sampled in 30 steps. For each family of $J$ views, we retain the peak and mean and compute the first circular moment of the responses.

$$p_k = \frac{\exp(1.5r_k)}{\sum_{l=0}^{J-1} \exp(1.5r_l)}, \qquad C + iS = \sum_{k=0}^{J-1} p_k \exp(i\phi_k). \tag{8}$$

The phase $\varphi_k$ maps one symmetry period onto the unit circle. The components $C$ and $S$ vary continuously across the angular boundary. Their resultant length decreases when incompatible views respond. These three quantities, together with the peak and mean, reduce the 54 filter responses to 25 feature maps.

All rotated copies share the same geometric parameters. Training therefore yields a characteristic geometry for each family, whereas the decoder assigns an orientation and deformation to each resolved region. To define the strain target, we fit a linear map from a regular polygon to the simulated ring and remove the rigid rotation. We penalize differences in predicted strain between neighboring pixels of the same ring type, with less weight across changes of orientation. The penalty stops at unresolved pixels and changes in ring size (Section S2.4). At a defect, this measure includes local relaxation relative to the ideal polygon.

### 5.3 Ring assignments and reconstruction of atomic sites

We trained the network on simulated lattices with known connectivity, including Stone–Wales rotations and 5–8–5 divacancies. In the experimental frames, we preserved the intensity difference between graphene and vacuum. The network estimates whether material is present, whether additional material may overlap it and whether the lattice can be resolved. It proposes a ring size wherever material is present. We retain the ring assignment, orientation and strain only where the lattice is resolved.

This distinction matters where a second layer of contrast partially obscures the lattice. In 180 held-out simulations, the network assigned the correct ring size to 75% of visible pixels beneath weak overlays. An earlier model that forced background and ring classes to compete recovered 34%. In the experimental image (Figure 4(a–c)), the narrow bridge between holes retains a recognizable lattice. The reconstructed sites coincide with many of the measured maxima, which appear magenta in the enlargement. The bright patch at the lower left yields few sites because the underlying lattice is poorly resolved.

The ring map in Figure 4(d) shows where hexagonal order persists. Figure 4(e) singles out neighboring pentagons and heptagons with a strong pair response. These are candidate defects. Verifying a common bond requires identifying the two atoms that the rings share. Figure 4(f) expresses orientation as a fraction of the symmetry period of each ring. The three strain maps in Figure 4(g–i) show how the fitted geometry varies within the remaining sheet. Dark regions denote missing measurements, including both holes and unresolved carbon.

Over the 50 frames of stack 13, the fraction of the image assigned to hexagons fell from 72.4% to 38.0% as the vacuum fraction rose from 5.6% to 27.8% (Figure S5). Candidate 5–7 pairs initially occupied 4.7% of the field, reached 13.2% at frame 27, and declined to 8.5% by the last frame. The loss of resolved material limits how far we can interpret this decline as a change in defect population.

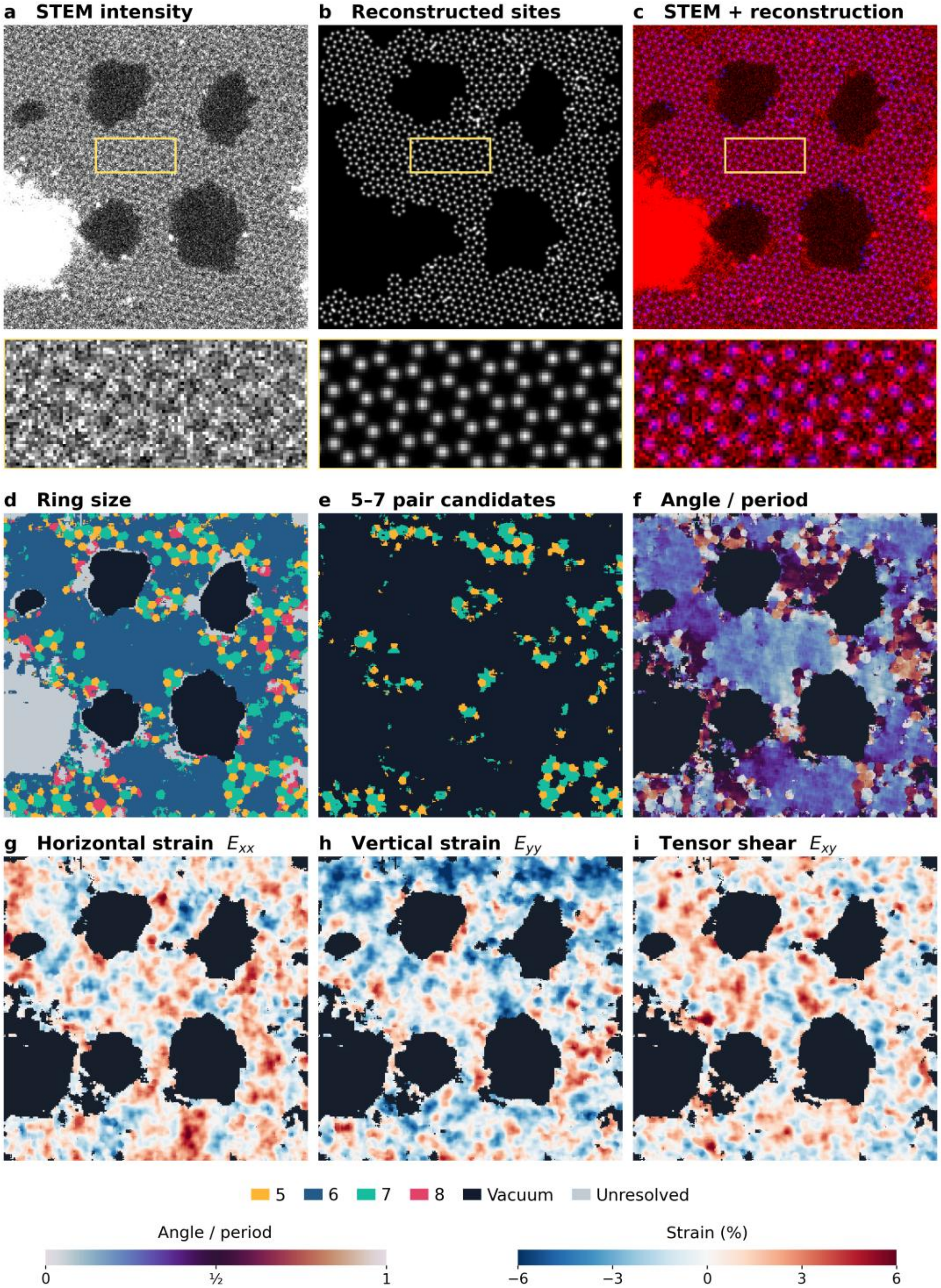

**Figure 4.** Ring topology and deformation in graphene, stack 13, frame 24. (a–c) STEM image, sites reconstructed from 653 ring centers and overlay. Red shows measured intensity, blue the reconstruction and magenta their overlap. The strips enlarge the boxed region. (d) Resolved ring sizes. (e) Candidate 5–7 pairs colored by constituent ring. (f) Orientation divided by the ring’s symmetry period ($360°/n$). (g–i) Horizontal and vertical strain and tensor shear relative to regular polygons. Dark pixels in (f–i) have no assigned geometry.

## 6 Stripe and triangle analysis in ferroelectric domain images

Our third example concerns domains written by moving a biased probe across (111)-oriented lead zirconate titanate (PZT) [68, 69]. Did the written stripes follow the intended direction, and how wide are the resulting bands? We use PFM phase images to measure stripe orientation, repeat distance, and width. In a separate set of amplitude images, we also examine triangular features and their relation to the surrounding stripes (Section S3).

## 6.1 Filters for stripes and triangles

A long, narrow rectangle can match a short segment of a stripe. It gives little information about the spacing of the bands on either side. We therefore extended a bank of soft rectangles and disks with pairs of directional sine and cosine filters. The two phases allow the response to follow a periodic pattern as it shifts across the image. Four triangular templates probe compact features. A shared encoder and decoder produce a class map and local estimates of width, pitch and orientation. We represent the stripe axis by $\cos 2\theta$ and $\sin 2\theta$ because a rotation of 180° leaves the axis unchanged.

## 6.2 Training and tests on simulated patterns

We generated stripe patterns with known widths, periods and orientations, including regions where two stripe directions meet. We added triangles and varied contrast, blur and noise independently of the geometry. On held-out simulations, the model located the stripes more reliably than the triangles. We therefore display triangular features in the experimental images as candidates. Section S3 gives the validation results for the phase and amplitude models separately.

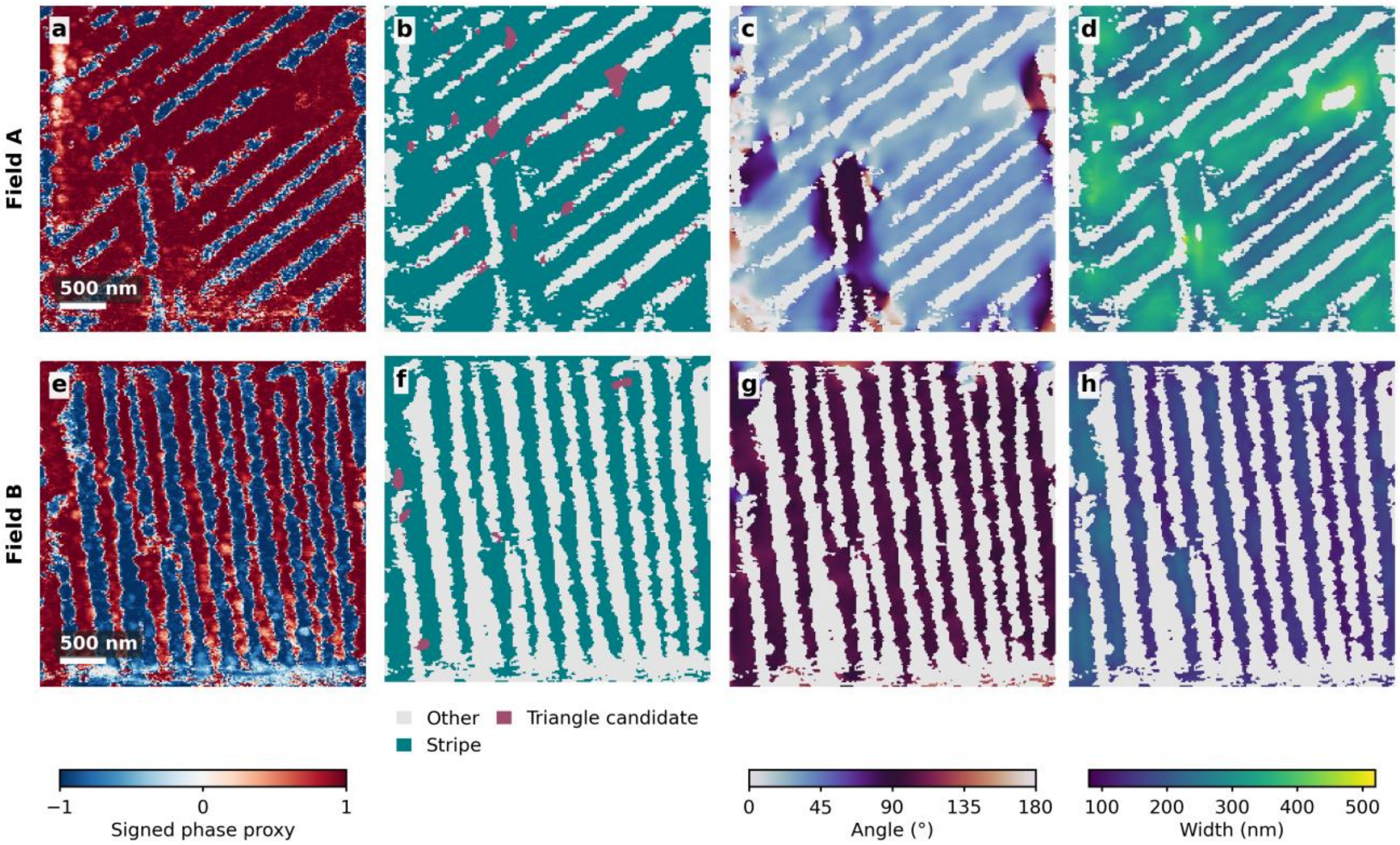

**Figure 5.** Stripe geometry in two PFM phase images of (111)-oriented PZT. Each row shows the signed phase contrast (a, e), predicted classes (b, f), stripe axis (c, g), and width (d, h). Geometry is displayed for positive bands with a stripe score above 0.5. Angles increase counterclockwise from the scan-plane x-axis and repeat after 180°. Magenta marks candidate triangles. Scale bars, 500 nm.

## 6.3 Stripe geometry in experimental images

The two fields in Figure 5 differ in both stripe direction and spacing. The upper field contains broad, oblique bands with local interruptions. The lower field contains narrower, nearly vertical bands. The orientation maps follow this change, and the width estimates decrease from the upper field to the lower one. Profiles taken across the stripes give the same trend. The two estimates differ most for the broader bands.

Across 14 scans, including revisits, the model trained on stripe lattices agreed more closely with the dominant Fourier direction than the original rectangle and disk model. Both measurements use the same images, so this comparison tests consistency. Independent wall positions would be needed to establish absolute width errors. In the amplitude images, we checked whether all three sides of a proposed triangle coincided with a contrast change. More than a third of the candidates fail this test (Section S3.4).

## 7 Nanoparticle morphology in electron micrographs

A nanoparticle can retain nearly the same projected area while its corners round or one side elongates. A measurement of area alone misses both changes. We therefore ask the network to identify the projected shape and estimate the dimensions and orientations that are meaningful for that shape.

### 7.1 Shape filters and geometric targets

We use soft rectangles with adjustable side lengths and orientations, together with disks of adjustable radius. The network combines the filter responses with image intensity to distinguish round particles, squares, rectangles and background. A second output gives the dimensions and orientation. A rectangle has an axis defined modulo 180°, a square has equivalent axes every 90°, and a disk has no preferred direction. We encode these symmetries in the training targets and display angles only for the corresponding particle classes.

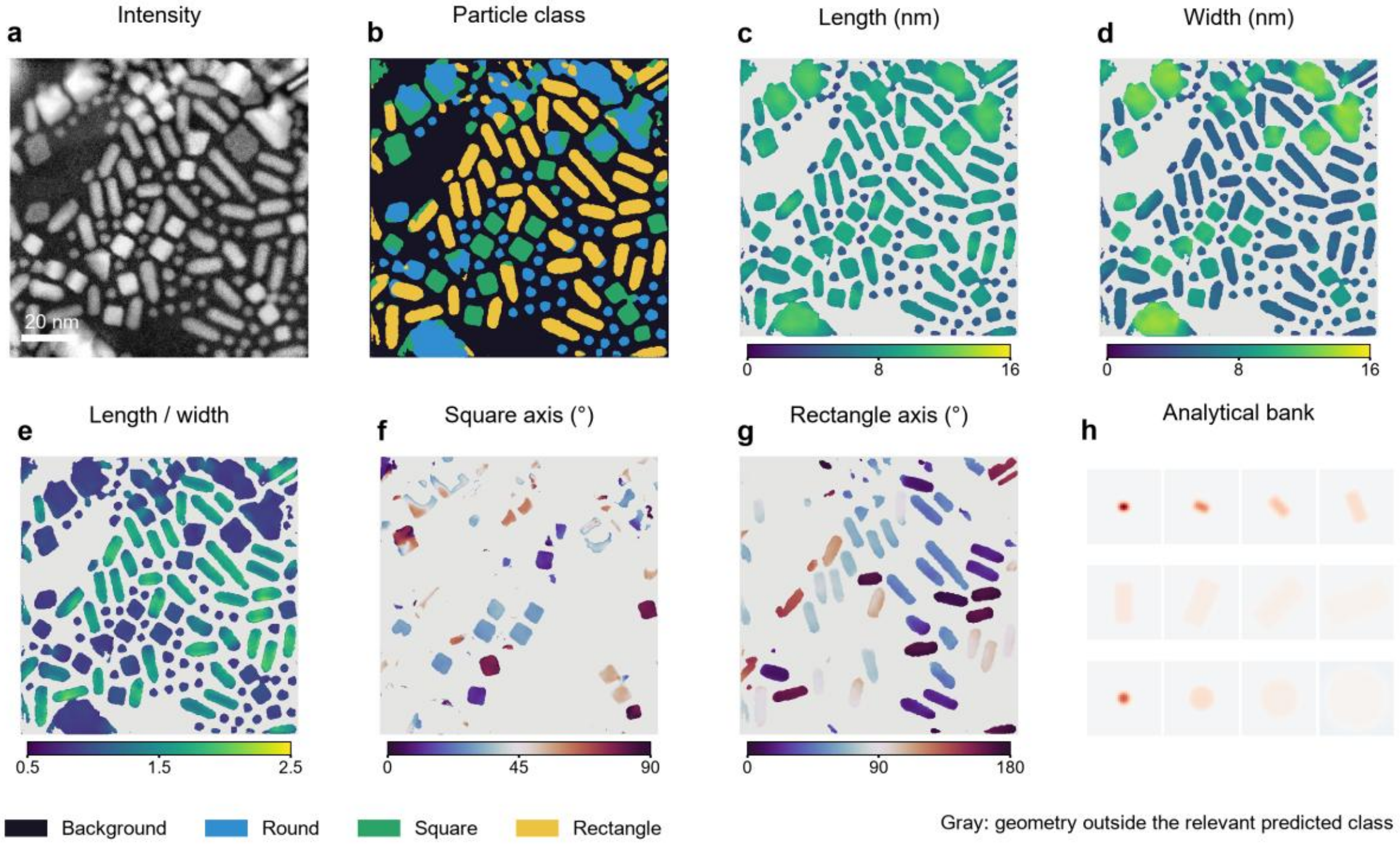

**Figure 6.** Projected shape and dimensions of mixed nanoparticles. (a) STEM image, scale bar 20 nm. (b) Predicted particle classes. (c–e) Length, width, and aspect ratio within predicted particles. (f, g) Square and rectangle orientations modulo 90° and 180°, respectively. Angles increase from right to down in image coordinates. Gray indicates positions where the quantity is undefined for the predicted class. (h) Twelve learned filters. Section S4 describes the pixel calibration.

We train on simulated scenes in which each particle has a known outline, size, and angle. By varying rounding, elongation and image contrast separately, we can test how much of the change in the predicted class comes from geometry. We also use continuous changes of shape to examine what happens near the boundary between classes (Section S4).

## 7.2 Experimental images and controlled changes in shape

The class map in Figure 6 separates rounded particles from those with visible corners and elongated outlines. Touching particles and weak edges remain difficult to separate. The length and width estimates make this ambiguity visible in the aspect-ratio map. We retain ratios below one because the two size outputs are estimated independently. A round outline establishes only the projected shape of a particle.

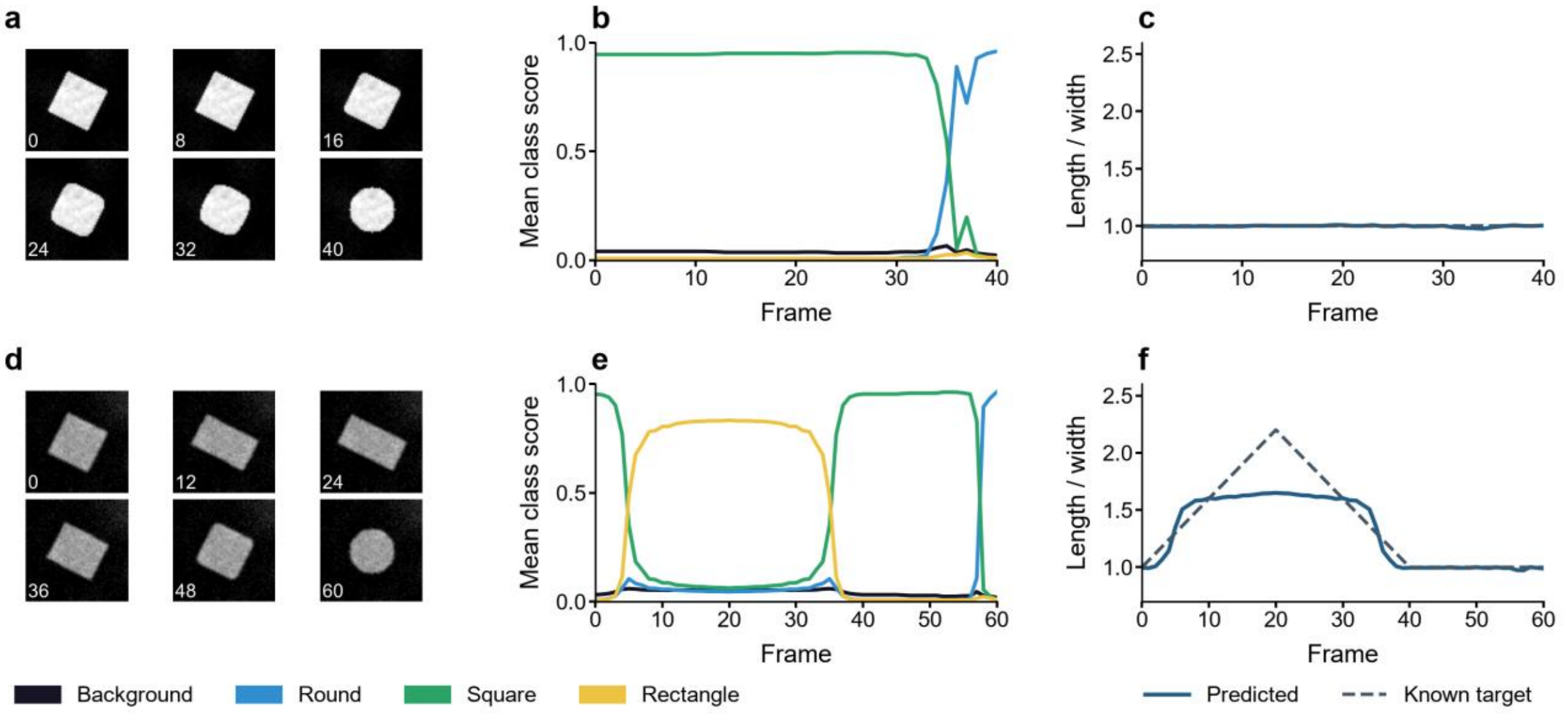

**Figure 7.** Controlled changes in simulated particle shape. (a–c) A square rounds continuously into a circle. (d–f) A square elongates into a rectangle, returns to a square and rounds into a circle. Each row shows representative images, class scores, and predicted (solid) and imposed (dashed) aspect ratios. Scores and dimensions are averaged over the known foreground, isolating the geometry estimate from errors in detection.

In the first sequence, the aspect ratio stays near one as the corners disappear and the preferred class changes from square to round (Figure 7(a–c)). In the second, the rectangle score rises as the particle elongates and falls as the sides return to equal length (Figure 7(d–f)). The predicted aspect ratio follows this progression but falls short of the imposed maximum. A correct shape assignment can therefore coexist with a substantial error in elongation.

# 8 From image descriptors to reward functions

An experimental objective need not be identical to the image-analysis target. A ShapeNet can provide a vector of calibrated descriptors, while a separate utility function evaluates those descriptors relative to the current goal. For successive observations, one possible action reward is

$$r_t = \mathrm{U}(\hat{d}(I_{t+1});\, g) - \mathrm{U}(\hat{d}(I_t);\, g) - \lambda \mathrm{C}(a_t) \tag{9}$$

Here $U$ evaluates the descriptor against a goal $g$, and $C$ represents the cost of action $a_t$, such as time, dose, or probe wear. A domain-writing experiment could reward movement toward a target stripe orientation or width. A particle experiment could reward a desired shape distribution.

In BFO, displacement and ordering maps could identify regions for further measurement. Changing the utility can change the goal without retraining the image model, provided that its descriptors remain sufficient and calibrated.

We see the most immediate use of this approach in experiments where the probe or the beam itself transforms the material and the target is a new structure. Tip-induced polarization switching in PFM can write domains of controlled size [70] and produce sequences with period doubling, quasiperiodicity and chaos [71]. Programmed trajectories can create stripe superdomains and other domain arrangements [68, 69]. In STEM, a focused electron beam can crystallize or amorphize a region and reposition individual atoms. Real-time image feedback has already been used to guide such transformations [67, 72, 73]. In all these cases, the objective is to create a specific geometry or periodicity: a stripe of given width and orientation, a doubled or quadrupled lattice period, or a particular defect configuration. A bank configured for these motifs would supply responses from which a predictor or measurement routine could estimate progress toward the target pattern.

A useful reward must distinguish structural change from changes in imaging conditions. Missing support, weak filter sensitivity, and uncertain predictions should therefore remain visible to the decision process. The studies here evaluate offline image analysis. Using the descriptors during an experiment additionally requires acquisition-to-result timing, stability on consecutive frames, and a test that the resulting decisions improve the experimental objective.

## 9 Discussion

The four examples differ in what must remain fixed as the image changes. In atomically resolved STEM images of BFO, the parent lattice defines the frame in which two- and four-cell displacements can be compared. In graphene, the filter preserves the number of vertices while allowing their positions to vary. For a stripe or a particle, the rotational symmetry determines when two apparent orientations describe the same object. Each of these choices puts a physical constraint on the image measurement before any training data are generated.

Filter widths, spacings, periods and angles can be inspected before and after training to check whether the parameters remain physically sensible. Constraining each kernel to an analytical family reduces the number of free filter parameters. Simulated labels allow training without experimental pixel annotations. Computational cost depends on the filter support, decoder, hardware, and number of images analyzed; it must be assessed separately from predictive accuracy. Multi-cell and sublattice-specific filters recover BFO ordering that the local displacement proxy suppresses. Depending on the task, the network returns physical descriptors or class maps used by subsequent measurement routines.

The choice of bank also limits sensitivity. Poor frequency or shape coverage can leave useful structures weakly represented. The broad coverage test for BFO fails even though the intended modes pass, and bright scan artifacts can also produce triangle detections in the PFM amplitude survey. Physical plausibility of the filters is therefore not enough: each bank must be calibrated against the experimental images, the simulator must reproduce the relevant imaging conditions, and independent references are needed before the descriptors can be trusted quantitatively. Among the examples here, only BFO has such a reference; for graphene and PFM, the comparisons test internal consistency. Designing a good bank also requires expertise in both the physics of the material and the imaging method, and a poorly chosen bank can perform worse than an unconstrained network. A new class of structures may require a new filter family and corresponding simulated training examples.

The examples also suggest how to test a proposed filter bank. Removing the extended BFO filters reveals which ordering amplitudes depend on them. In graphene, superimposing reconstructed sites on the measured intensity shows where a ring assignment accounts for the local contrast. For written stripes, profiles across the bands provide a second estimate of width. For particles, continuous changes in shape expose errors that a classification score hides. These tests can be applied to optimized classical workflows [41, 42] and to networks with unrestricted kernels using the same input images and targets.

## 10 Conclusions

We introduced ShapeNets for measuring structures whose geometry can be specified before training. In Sm-doped bismuth ferrite, sublattice filters mapped polar displacement and distinguished two- and four-cell modulations. In graphene, ring filters identified candidate defects and yielded local orientations, deformation fields and reconstructed atomic sites. At larger scales, the same approach measured stripe geometry, identified triangular contrast in ferroelectric domains and estimated the projected dimensions and orientation of nanoparticles.

The choice of filter family determines which changes in structure are easy to measure and which can escape detection. The analogy with Kolmogorov–Arnold networks lies in the choice of what to learn. A KAN adjusts functions of scalar inputs. A ShapeNet adjusts spatial filters whose parameters describe a physical geometry. Those parameters can be inspected after training, and the sensitivity of the resulting bank can be tested by imposing known changes in a simulated structure.

In future experiments, calibrated ShapeNet outputs could serve as state variables for selecting measurements and as inputs to reward functions for creating a target structure. Stripe orientation and width, lattice-modulation amplitudes, defect configurations, and particle dimensions provide concrete targets for this use. Integrating these descriptors with acquisition and testing their stability during repeated measurements would connect the offline workflows demonstrated here to real-time experimental control.

## Acknowledgements

This work was supported by the U.S. National Science Foundation through the Programmable Cloud Laboratories program under Award No. 2607469, ATHENA (Advanced Testbed for High-throughput Experimentation in Nano- and Atomic Science). C. C. B., C. D. L. and B. M. C. acknowledge support for nanoparticle synthesis from the U.S. Department of Energy, Office of Science, Office of Basic Energy Sciences, as part of the Energy Frontier Research Centers program: The Center for the Science of Synthesis Across Scales under Award Number DE-SC0019288.

## Data availability

The Sm-doped $BiFeO_3$ images and unit-cell parameters are available on Zenodo [58]. The graphene STEM movies are available through Oak Ridge National Laboratory and Zenodo [62]. The graphene notebook downloads the numerical archive, generates the training data and produces the maps and figures. The PFM and nanoparticle images were provided by the contributing groups. Requests for access to those images should be directed to the corresponding authors, as redistribution requires the data providers’ permission.

# Supplementary Materials

The four sections follow the order of the experiments in the main text. Each describes the image calibration, filter construction, training targets and tests used to interpret the experimental maps.

## S1 Polar displacements and ordering in Sm-doped $BiFeO_3$

### S1.1 Data and calibration

The dataset [58] contains 14 HAADF-STEM images with paired unit-cell parameters. The 0, 7, 10, 13 and 20% Sm compositions have 3, 5, 2, 2 and 2 fields, respectively. We read the native pixel spacing from the image metadata and indexed the parent lattice using Fourier peaks and the relative brightness of the corner and central columns. In the 13% Sm example, a native pixel spans 15.625 pm and the parent cell measures approximately 412 × 402 pm.

A registered 120 × 120-pixel neighborhood spans ten parent cells along each axis. The network predicts two components each of local and uniform displacement, followed by 14 coefficients each for P and the A and B sublattices. For each displacement component the seven coefficients represent alternation along u, along v and along both axes, and the sine and cosine of each diagonal quarter-order mode.

### S1.2 Filter construction and sensitivity

We sum Gaussian profiles and spatial derivatives at sites fixed by the parent lattice. The bank includes 60 local B-site responses on 5 × 5 sites and 27 A-site registration responses on 6 × 6 sites. Another 18 filters sample the A sites at (½, 0), (0, ½) and (½, ½) cycles per cell. The final 48 sample A or B sites with sine and cosine weights at (¼, ¼) and (−¼, ¼). These extended filters span 10 × 10 A sites or 9 × 9 B sites. Translation by four parent cells along either axis repeats a diagonal quarter-order pattern. Each kernel has zero mean and unit Euclidean norm (Figure S1).

The initial profile widths are 0.8, 1.25 and 1.8 pixels on the registered grid. During training we constrain widths to 0.5–2.8 pixels, allow changes of ±8% in spacing, ±0.6 pixel in offset and ±0.1 rad in rotation, and allow the quarter-order wavevectors to vary by ±0.03 cycles per cell. The bank has 15 shared trainable parameters.

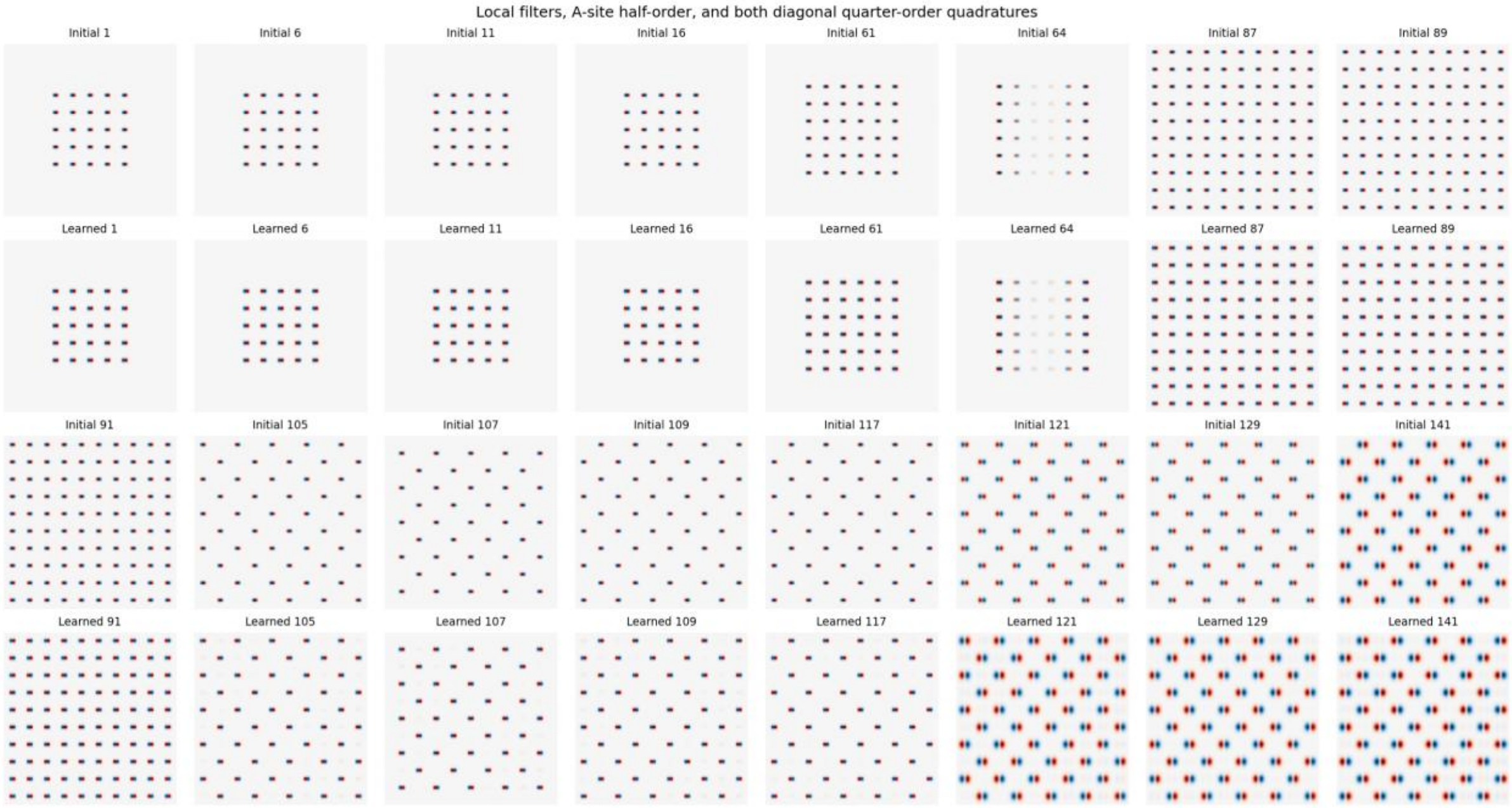

**Figure S1.** Initial and trained BFO filters for local displacement, registration and half- and quarter-order modulations. A common intensity scale within each pair shows how the signed weights change during training.

We first compared the maximum normalized response of the bank at each measured Fourier peak with a −6 dB cutoff (Figure 2(c)). We then imposed the candidate displacement modes on the two sublattices. The trained 153-filter bank responded consistently to 18 of 22 candidates that passed the frequency check, compared with 10 for the initial bank and 6 for the trained 87-filter bank. For uniform displacement, we removed the response to rigid translation and changes in column intensity before testing relative motion of the two sublattices.

## S1.3 Training and model comparison

The 153 filter responses feed two dense layers of 128 and 64 units with SiLU activation and a linear layer with 46 outputs (Figure S2). We calculated all targets from simulated coordinates after distortion and registration. We trained for up to 40 epochs with AdamW, batches of 128 and learning rates of 0.001 for the decoder and 0.00025 for the bank (Figure S3). The 87-filter model has the same hidden widths but fewer input weights. The comparison therefore tests the practical effect of adding the extended responses, including the change in model size.

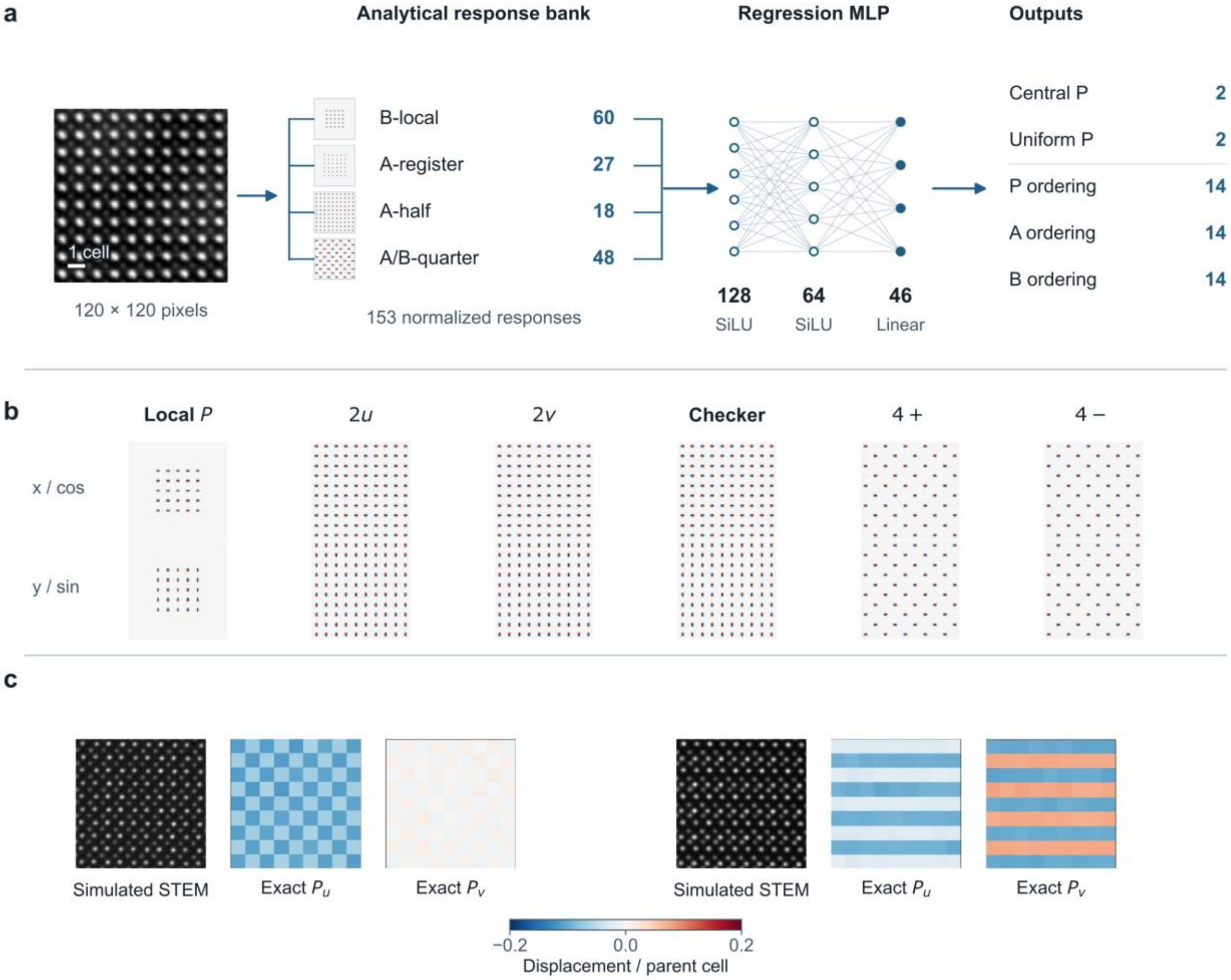

**Figure S2.** Atomic-lattice ShapeNet and simulated training examples. (a) The registered neighborhood, four filter families and decoder. (b) Trained derivative and quadrature pairs, each normalized to its own maximum absolute weight. (c) Two simulated neighborhoods with their exact displacement components in parent-cell units. The experimental displacements were reserved for evaluation.

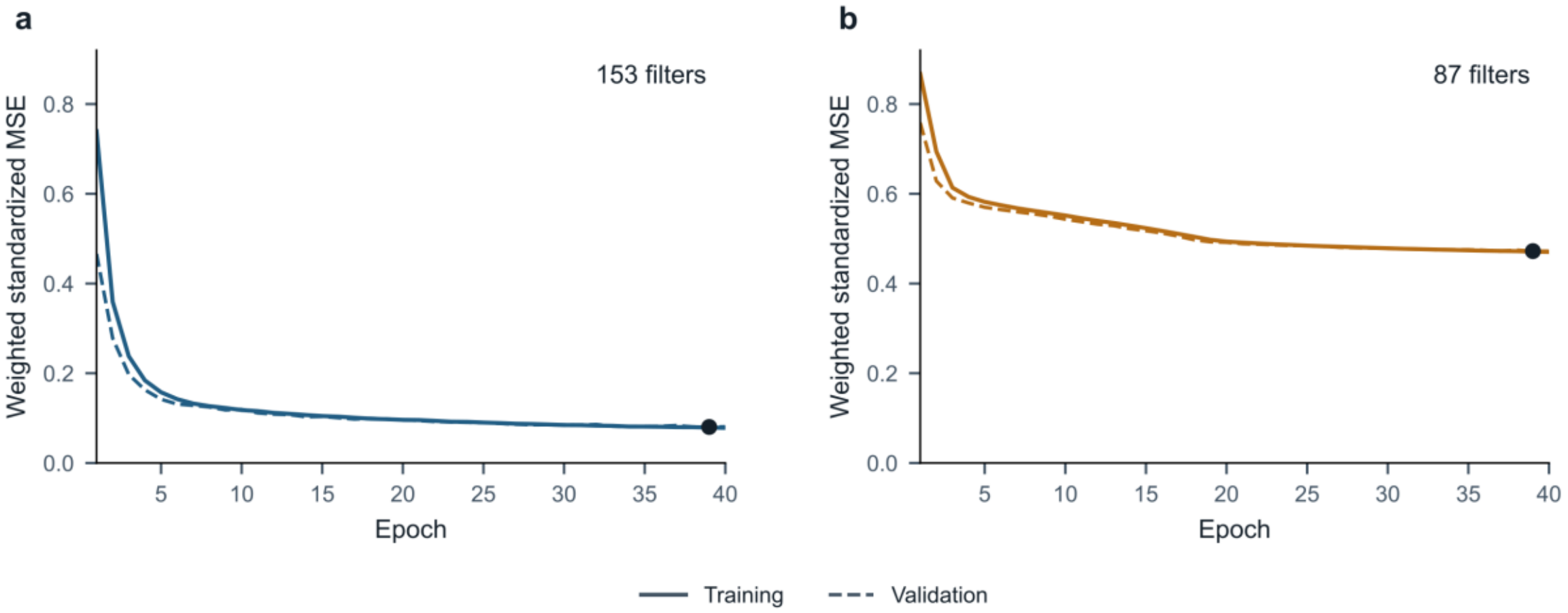

**Figure S3.** Training and validation loss over 40 epochs for the 153- and 87-filter BFO models. Symbols mark the selected epochs.

On held-out simulations, adding the extended filters reduced the root mean square error for P ordering from 0.00915 to 0.00411 parent spacings. The uniform displacement error increased from 0.00640 to 0.00905. Across the 14 experimental fields, the mean absolute error for the half-v amplitude fell from 2.59 to 1.79 pm. The corresponding errors for the two diagonal quarter-order amplitudes fell from 1.82 to 1.44 pm and from 1.93 to 1.48 pm. The reference amplitudes were fitted to the deposited displacement vectors. Adjacent estimates share cells in overlapping $9 \times 9$ windows.

## S1.4 Experimental maps and interpretation

The four-corner average in equation (4) multiplies an A-site mode by $\cos(\pi q_u) \cos(\pi q_v)$. It removes the three half-order modes and transmits half of each diagonal quarter-order amplitude. This cancellation occurs within a cell. Averaging the displacement over neighboring cells is a different operation and can produce a zero mean even if the local magnitude is large (Figure S4).

We estimated the areas in Figure 3(a–c) from saved color maps using a 10 pm threshold. The local signal is $|P|$. For the doubled signal we used the largest half-order amplitude across both sublattices and all three modes. For the four-cell signal we used the largest diagonal quarter-order amplitude across both sublattices. The upper caps include saturated pixels whose threshold status is ambiguous. These bounds describe clipping uncertainty alone. Quantization of the color scale also limits precision.

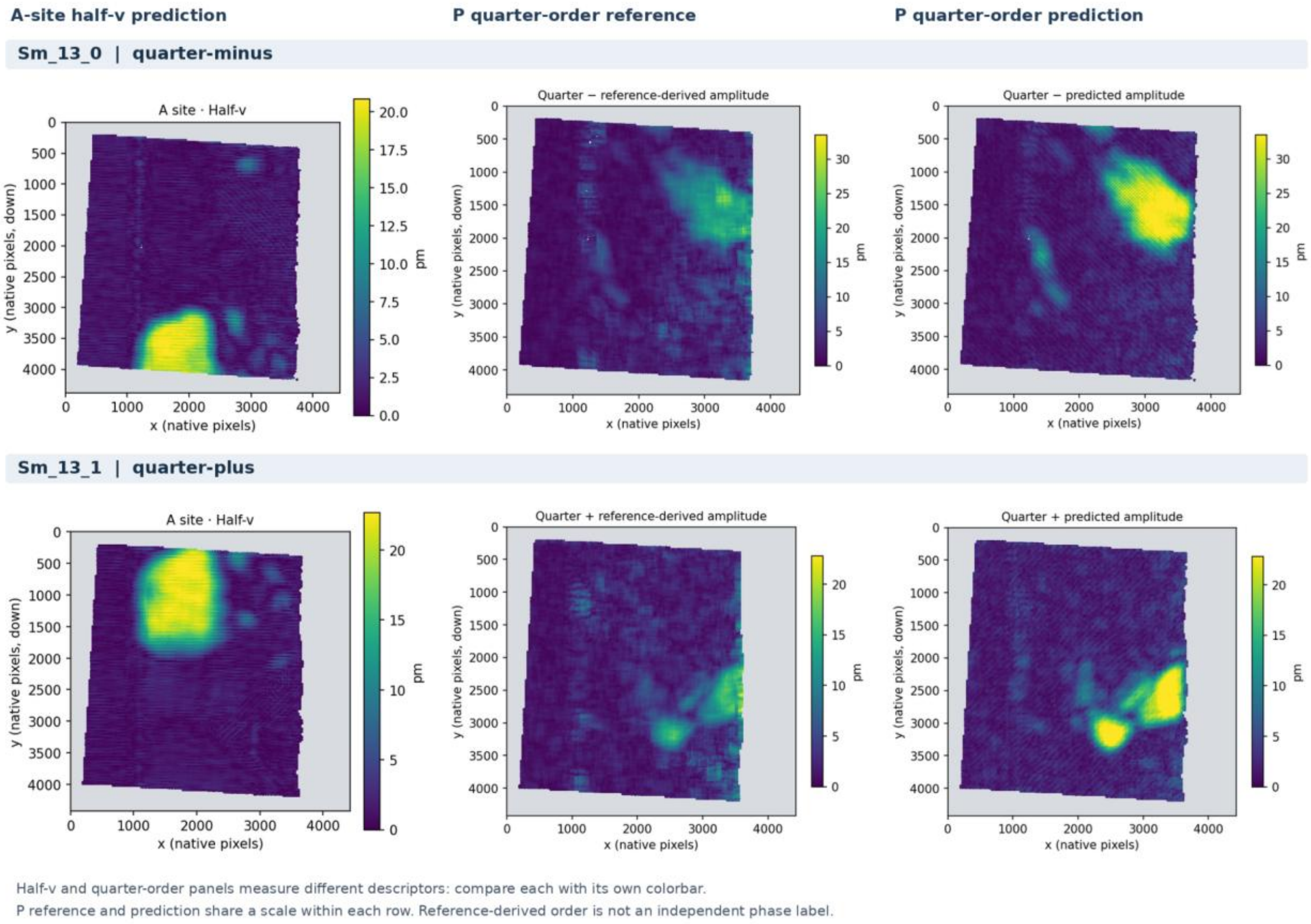

**Figure S4.** Two fields at 13% Sm. The A-site half-v amplitude is shown alongside the fitted and predicted diagonal quarter-order amplitudes of P. The fields favor opposite diagonal variants. Magnitudes alone cannot identify a change of sign across a boundary.

# S2 Ring topology and local deformation in graphene

## S2.1 Data and calibration

We used the ten graphene STEM movies from Dyck [62] under CC BY 4.0 (https://creativecommons.org/licenses/by/4.0/). We resampled, segmented and reconstructed the images. In the first frame of each movie, a sixfold search located the first reciprocal shell. For a square image of width N and a shell radius r in Fourier bins, the nearest-neighbor distance is 2N/(3r) pixels. Lanczos resampling to the nearest even width to 9.9r gives approximately 6.6 pixels per carbon–carbon bond. We held this grid fixed within each movie. Stack 13 was resampled from 1,024 to 374 pixels per side.

Let $I$ denote the resampled intensity multiplied by 1,000. We supplied the network with $u = (I - V)/(C - V)$ and a copy clipped to [−0.3, 4], where $V$ and $C$ are scalar reference levels for vacuum and carbon. In Stack 13 the respective pairs were (−5.90, −3.65), (−6.17, −4.05) and (−6.28, −4.45) at frames 0, 24 and 49. We interpolated the levels linearly between these frames. We applied no spatial background subtraction, local contrast equalization or Fourier denoising.

## S2.2 Filter construction and sensitivity

We express lengths in pixels of the resampled input unless stated otherwise. For ring size n, the ideal angle $\alpha j$ is defined in equation (5). The learned fractional radius correction $\rho j$ and angular offset $\delta j$ produce the coordinates

$$\mathbf{v}_j = \frac{d(1+\rho_j)}{2\sin(\pi/n)} \begin{pmatrix} \cos(\alpha_j + \delta_j) \\ \sin(\alpha_j + \delta_j) \end{pmatrix}, \qquad \mathbf{m}_j = 1/2\,(\mathbf{v}_j + \mathbf{v}_{j+1}). \tag{S1}$$

Indices wrap modulo $n$. The parameters $a_j$, $b_j$ and $c$ are unconstrained real numbers. We set

$$\rho_j = 0.095\tanh a_j, \qquad \delta_j = 0.095\tanh b_j, \qquad d = 6.6(1 + 0.13\tanh c). \tag{S2}$$

The nominal side length lies between 5.742 and 7.458 pixels. A vertex can change its radius by up to 9.5% and its angle by up to 0.095 rad (5.44°). Adjacent angles therefore remain ordered even for the octagon, whose ideal increment is 45°. The cyclic list preserves a closed polygon while individual edge lengths can differ from the nominal side.

For the pair, we start from two separately parameterized polygons of unit nominal side. We select the closing edge of each polygon and define its midpoint, edge vector and perpendicular vector by

$$\mathbf{o} = 1/2\,(\mathbf{v}_0 + \mathbf{v}_{n-1}), \quad \mathbf{e} = \mathbf{v}_0 - \mathbf{v}_{n-1}, \quad \mathbf{t} = (e_y, -e_x)^T. \tag{S3a}$$

$$A(\mathbf{v}) = \frac{1}{\|\mathbf{e}\|^2} \begin{pmatrix} \mathbf{t}^T \\ \mathbf{e}^T \end{pmatrix} (\mathbf{v} - \mathbf{o}). \tag{S3b}$$

The map $A$ sends the endpoints to (0, ±½). We use the transformed pentagon and the negative of the transformed heptagon, then multiply both by the same learned pair length. Removing the duplicated endpoints and shared midpoint leaves 5 + 7 − 2 vertices and 5 + 7 − 1 midpoint profiles. The origin lies on the shared bond. It differs from the center of either constituent ring.

## Site profiles and optimization

For a radial displacement vector r, the positive-centered profile in equation (6a) follows from the two-dimensional Gaussian. We absorb the scale factor into the definition so that every site contributes unity at its center before overlap with neighboring profiles.

$$L_\sigma(\mathbf{r}) = -\frac{\sigma^2}{2} \nabla^2 \exp\left(-\frac{\|\mathbf{r}\|^2}{2\sigma^2}\right) = (1 - t)e^{-t}, \qquad t = \frac{\|\mathbf{r}\|^2}{2\sigma^2}. \tag{S4}$$

The profile crosses zero at a distance of $\sqrt{2}\sigma$ and reaches its negative minimum at $2\sigma$. Thus the learned width changes both the extent of the positive peak and the distance at which a neighboring bright column suppresses the response. Within a family all vertices share the atomic width and all bond midpoints share the second width.

$$\sigma_a = 1.38 + 0.46\tanh u_a, \quad \sigma_b = 1.22 + 0.44\tanh u_b, \quad g = 0.18 + 0.38\tanh u_g. \tag{S5}$$

Here $u_a$, $u_b$ and $u_g$ are independent variables for each family. We sample after $2 \times 2$ average pooling. We therefore divide every coordinate and both widths by two on the kernel grid, whose integer coordinates run from −9 to 9 along each axis. The gain is dimensionless. We rotate the continuous site coordinates before evaluating the profiles, avoiding repeated interpolation of pixelated kernels.

## Derivatives of a site profile

For $\mathrm{r} = \mathrm{x} - \mathrm{v}$, differentiating equation (S4) gives the following sensitivities to site position and width.

$$\frac{\partial L_\sigma(\mathbf{x}-\mathbf{v})}{\partial \mathbf{v}} = \frac{(2-t)e^{-t}}{\sigma^2}(\mathbf{x}-\mathbf{v}), \qquad \frac{\partial L_\sigma}{\partial \sigma} = \frac{2t(2-t)e^{-t}}{\sigma}. \tag{S6}$$

The derivative for a vertex has a direct contribution from its atomic profile and contributions from the two incident midpoints. Each midpoint moves by half the displacement of that vertex if the other endpoint is fixed. In the paired filter, changing an endpoint of the common edge also changes the coordinate frame in equation (S3b). Automatic differentiation includes these dependencies.

Write $h$ for a vector of 361 unnormalized kernel samples, $P$ for the centering matrix and $K$ for the centered unit vector. For any learned parameter $\eta$, the derivative of the sampled kernel is

$$\frac{\partial K}{\partial \eta} = \frac{(\mathbf{I}-KK^T)P}{\|Ph\|_2}\frac{\partial h}{\partial \eta}, \qquad P = \mathbf{I} - \frac{\mathbf{1}\mathbf{1}^T}{361}. \tag{S7a}$$

Centering removes the constant component of a perturbation. The second projection removes the component parallel to the normalized kernel. Consequently, a common increase in the amplitude of all profiles leaves the response unchanged. Varying the relative midpoint coefficient generally changes the kernel shape and remains observable.

For a parameter shared among the rotated views, the derivative of the training loss accumulates over the view index and all image positions. For one image this gives

$$\frac{\partial \mathcal{L}}{\partial \eta} = \sum_{k=0}^{J-1} \sum_{\mathbf{x}} \frac{\partial \mathcal{L}}{\partial r_k(\mathbf{x})} \sum_{\mathbf{u}\in\Omega} I_s(\mathbf{x}+\mathbf{u}) \frac{\partial K_k(\mathbf{u})}{\partial \eta}. \tag{S7b}$$

## Angular sampling and fitted geometry

For $J$ views and nominal symmetry order $s$, we rotate the site coordinates by $\theta_k$ on the image grid. The phase in equation (8) includes the conversion from downward image rows to angles measured counterclockwise from the positive horizontal axis.

$$\theta_k = \frac{2\pi k}{sJ}, \qquad \phi_k = -s\theta_k + \phi_0, \qquad k = 0, \ldots, J-1. \tag{S8}$$

For a single ring, $\mathrm{s} = \mathrm{n}$ and the phase offset is $\pi$, reflecting the half-step angular origin of equation (5). For the directed pair, $\mathrm{s} = 1$ and the offset is zero. The six angular samples of a hexagon are therefore separated by 10°. The 30 views of a pair are separated by 12°.

A uniform response gives a vanishing first circular moment. If one view dominates, the moment approaches a unit vector. We pass $C$, $S$ and the square root of $C^2 + S^2 + 10^{-7}$ to the decoder. Opposite phases can cancel, so a small magnitude does not uniquely identify a weak signal. The discrete sampling and learned vertex corrections also limit exact rotational symmetry.

**Table S1.** Fitted graphene filters. Side lengths and profile widths are in resampled image pixels before pooling. The side of the 5–7 pair is the shared bond length. Gain is the relative weight of the midpoint profiles.

| Motif | Views | Step | Side | Atom $\sigma$ | Bond $\sigma$ | Gain |
| --- | --- | --- | --- | --- | --- | --- |
| 5-ring | 6 | 12° | 6.540 | 1.465 | 1.200 | 0.055 |
| 6-ring | 6 | 10° | 6.841 | 1.468 | 1.179 | 0.092 |
| 7-ring | 6 | 8.57° | 6.576 | 1.540 | 1.117 | 0.001 |
| 8-ring | 6 | 7.50° | 6.736 | 1.221 | 1.183 | 0.188 |
| 5–7 pair | 30 | 12° | 6.499 | 1.750 | 1.523 | 0.372 |

Table S1 gives the fitted lengths, profile widths and gains. The four single rings and the two constituents of the pair have 38 vertices. Their radial and angular adjustments give 76 active parameters. Five side lengths, ten widths and five midpoint weights bring the total to 96, compared with 19,494 coefficients for 54 unrestricted kernels on a $19 \times 19$ grid. The implementation reserves 20 additional entries for padding.

The fitted heptagon has a midpoint weight of 0.001, whereas the pair retains a weight of 0.372. This coefficient describes the signed kernel before normalization. It cannot be interpreted as a measurement of bond charge. The nominal side lengths changed by at most 0.015 pixel during fine-tuning from the preceding direct-intensity checkpoint.

As a numerical check, we rebuilt the 54 kernels by direct radial summation at the fitted site coordinates and compared them with the factorized tensor implementation. The largest absolute discrepancy was $8.0 \times 10^{-7}$ per coefficient. This checks the implementation of the profile and normalization, independently of classification accuracy.

### S2.3 Training and model comparison

After $2 \times 2$ average pooling, we multiply the structural input by 1.6 before correlation. The 25 response features and two intensity channels enter five $3 \times 3$ convolutions with 32 channels, dilation factors of 1, 1, 2, 2 and 1, batch normalization and SiLU activation. A $1 \times 1$ projection produces 88 channels. A twofold pixel shuffle rearranges them into 22 maps at the input sampling. The network contains 47,980 trainable parameters. We use reflection padding and process each full frame independently.

We triangulated a lattice of ring centers and placed carbon atoms at the triangle centroids. Changing the connectivity generated single and multiple Stone–Wales bond rotations, isolated disclinations and 5–8–5 divacancies. We relaxed the coordinates with first- and second-neighbor springs and applied rotations, affine distortions and smooth displacement fields. Weak additive overlays retained the underlying labels. Opaque regions and holes excluded the covered pixels from ring supervision.

We varied atomic contrast and noise independently. The carbon lattice signal was scaled about its mean with a modulation factor between 0.16 and 0.49. The noise amplitude ranged from 0.35 to 0.81 in vacuum-to-carbon units and fell to 65% of that amplitude in holes. Spatially permuted images were included as unresolved examples. The second double-rotation geometry and the four-rotation geometry were held out for testing.

We trained in five stages. The first four introduced ring identity and orientation, background classes, octagons and strain, and direct intensity inputs, using 280, 448, 480 and 480 training scenes, respectively. The final stage separated topology from visibility and overlap. We trained on 600 scenes, selected epoch 7 by minimum loss on 96 validation scenes and tested on 180 additional scenes. Only the central $64 \times 64$ pixels of each $96 \times 96$ input contributed to the loss. AdamW used batches of 16 and initial learning rates of 0.00045 for the filters and 0.0013 for the decoder. We multiplied both rates by 0.32 before epochs 7 and 10.

## Targets and supervision

On visible ring pixels we used a cross-entropy term with relative class weights 1, 3, 3 and 5 for six-, five-, seven- and eight-membered rings, respectively, and a soft Dice loss. Their coefficients were 1.8 and 1. The pair target came from the simulated shared edges. We combined its binary cross-entropy, with positive pixels weighted by 3, and its Dice loss with coefficients 1 and 0.4.

The vacuum, overlap and visibility targets contributed binary cross-entropy plus 0.4 times their Dice loss, together weighted by 1.7. We used squared errors for the angular vectors and center heatmap with coefficients 0.65 and 12, respectively. The final term was a smooth absolute error on the three strain components scaled by 20. Only visible regions contributed to the strain loss.

A four-way softmax predicts ring size. Separate sigmoid outputs identify vacuum, possible overlap, visibility and pair membership. Scores of 0.5 define the binary decisions. A 5–7 candidate requires a pair score of at least 0.5 on a resolved pentagon or heptagon pixel and the opposite resolved type within a centered $13 \times 13$ window. On held-out simulations, pair Dice increased from 0.533 to 0.611 relative to the earlier model. Recall increased from 0.387 to 0.500 and precision decreased from 0.858 to 0.786.

## S2.4 Orientation, deformation and experimental maps

The decoder estimates two components (an, bn) for each ring family. The predicted angle and the phase in Figure 4(f) are

$$\hat{\theta}_n = \frac{\text{atan2}(b_n, a_n) \bmod 2\pi}{n}, \qquad \psi_n = \frac{n\hat{\theta}_n}{2\pi}. \tag{S9}$$

The plotted phase wraps at one period of the selected polygon. Thus the same color in a pentagon and a hexagon need not indicate the same angle in degrees. The pair orientation uses a separate vector directed from the pentagon toward the heptagon.

Let $P$ and $X$ contain the centered vertices of the regular and distorted polygons in cyclic order. We used the pseudoinverse of $P$ to obtain the deformation gradient, its left stretch and the strain target

$$F = XP^{+}, \qquad V = (FF^T)^{1/2}, \qquad E = V - I. \tag{S10}$$

Rigid rotation leaves this strain zero. At defects it includes relaxation relative to a regular polygon. We regularized the predicted tensor field by minimizing

$$\min_{E} \sum_i \| E_i - \hat{E}_i \|_F^2 + \lambda \sum_{\langle i,j \rangle} w_{ij} \| E_i - E_j \|_F^2. \tag{S11}$$

The sum runs over horizontal and vertical neighbors. For two resolved pixels of the same ring size n we use the weight $\exp[-2(1 - \cos(n\Delta\theta))]$, where $\Delta\theta$ is the orientation difference. All other edges have zero weight. We used 32 Jacobi iterations with $\lambda = 2$, independently in each frame. On correctly classified synthetic ring pixels, the root mean square error across the three components fell from 3.51 to 3.43 percentage points. Scan distortion and local relaxation both contribute to the experimental estimates.

## Recovering atomic coordinates

We located maxima in a $7 \times 7$ window on the center heatmap after Gaussian smoothing with a width of 0.5 pixel. We excluded a ten-pixel border and required a peak above 0.32, a conditional ring score of at least 0.62 and an angular vector magnitude of at least 0.42. We refined each center by weighting the positions in a $5 \times 5$ neighborhood by their squared heatmap values.

We rotated each regular polygon by the predicted angle and applied the local stretch at the detected peak. We merged connected groups of vertices within 2.25 pixels and placed a unit-height Gaussian of width 1.25 pixels at each group mean. We did not fit the positions to intensity maxima.

The reconstruction in Figure 4 uses 505 hexagons, 86 pentagons, 56 heptagons and six octagons. Their 3,900 vertices yielded 1,727 merged sites. We used the local strain at each peak before spatial smoothing to reconstruct the sites and the regularized field for panels (g–i). For the red and blue channels we clipped $(u + 0.55)/3$ and the rendered intensity, respectively, to $[0, 1]$. The enlargement spans 98 × 42 pixels.

## Time evolution

The median vertical strain over resolved hexagons was −1.37%, −0.85% and −1.50% at frames 0, 24 and 49, respectively (Figure S5). Restricting the analysis to the 29,365 pixels assigned to hexagons at all three times gave −1.51%, −1.17% and −1.80%. The trend persists under a common mask. The frames were analyzed without drift registration, so these measurements refer to fixed image positions and can sample different atoms over time.

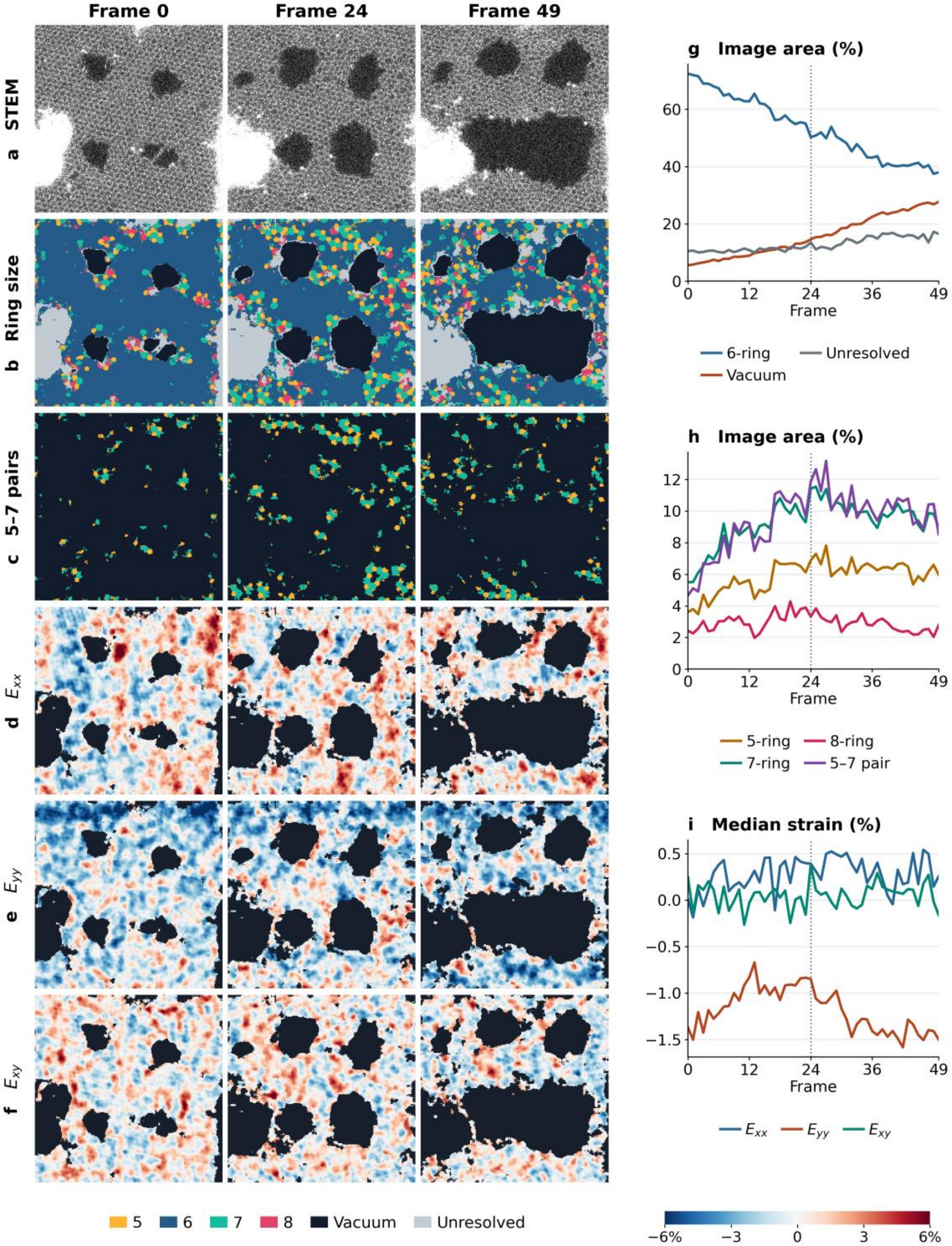

**Figure S5.** Evolution of graphene in stack 13. (a–f) STEM intensity, resolved ring size, candidate 5–7 pairs and three strain components at frames 0, 24 and 49. (g, h) Fractions of total image area. Pair pixels also contribute to their constituent ring classes. (i) Median strain over resolved hexagons. Dotted lines mark frame 24.

# S3 Stripe and triangle analysis in PFM images

## S3.1 Data and calibration

The phase analysis uses 14 trajectory-lithography scans, including revisits. We crop 16 pixels from each edge of the $256 \times 256$ images without resampling. The input is the cosine of the phase relative to its dominant axial reference, rescaled to [0, 1]. Figure 5 shows the positive contrast polarity. For the comparison with Fourier estimates we combine both polarities using an axial mean.

The separate amplitude survey contains 973 distinct scans. Of these, 793 formed the development set. A second set contained 95 primary and 84 weak scans, and one additional weak scan came from a separate source. Primary and weak refer to whole-image screening. We used 48 phase-scrambled development crops as background texture in the simulations. Signed scan spacings account for unequal sampling and axis reversal.

## S3.2 Filter construction and sensitivity

For the phase images we extended eight soft rectangles and four disks with eight directional sine–cosine pairs and four blurred triangular masks. The stripe filters have a 20-pixel carrier period and a Gaussian envelope of width 5.3 pixels on a $17 \times 17$ grid. A multiscale encoder and decoder predict three classes and local stripe width, pitch and axial direction.

The amplitude model uses a fixed bank with periods of 8, 13 and 21 pixels, eight axes and two phases. Gaussian widths normal and parallel to the stripe are 4.4 and 5.0 pixels. Twelve triangular templates span six orientations and two shapes. Pooling the responses gives 12 features. The decoder combines three scales with 16, 24 and 32 channels and predicts three class scores. Only the decoder is trained (Figure S6).

## S3.3 Training and model comparison

For the phase model we used 480 simulated training images, 96 validation images and 120 test images. We selected the lowest validation loss during 18 epochs. Stripe and triangle Dice scores were 0.97 and 0.74 on the test set. Within the true stripe masks the mean absolute errors were 3.3° for orientation and 1.2 pixels for width.

For the amplitude model we trained on 640 scenes for 16 epochs and selected the highest triangle Dice score on 96 validation scenes. The loss combined weighted cross-entropy with 0.55 times the triangle Dice loss. On 96 separate simulations, matching polygons at an intersection over union of at least 0.50 gave 31 matches, 7 false detections and 17 misses. The width routine returned a value in 67 of 72 periodic controls and rejected all 24 aperiodic controls.

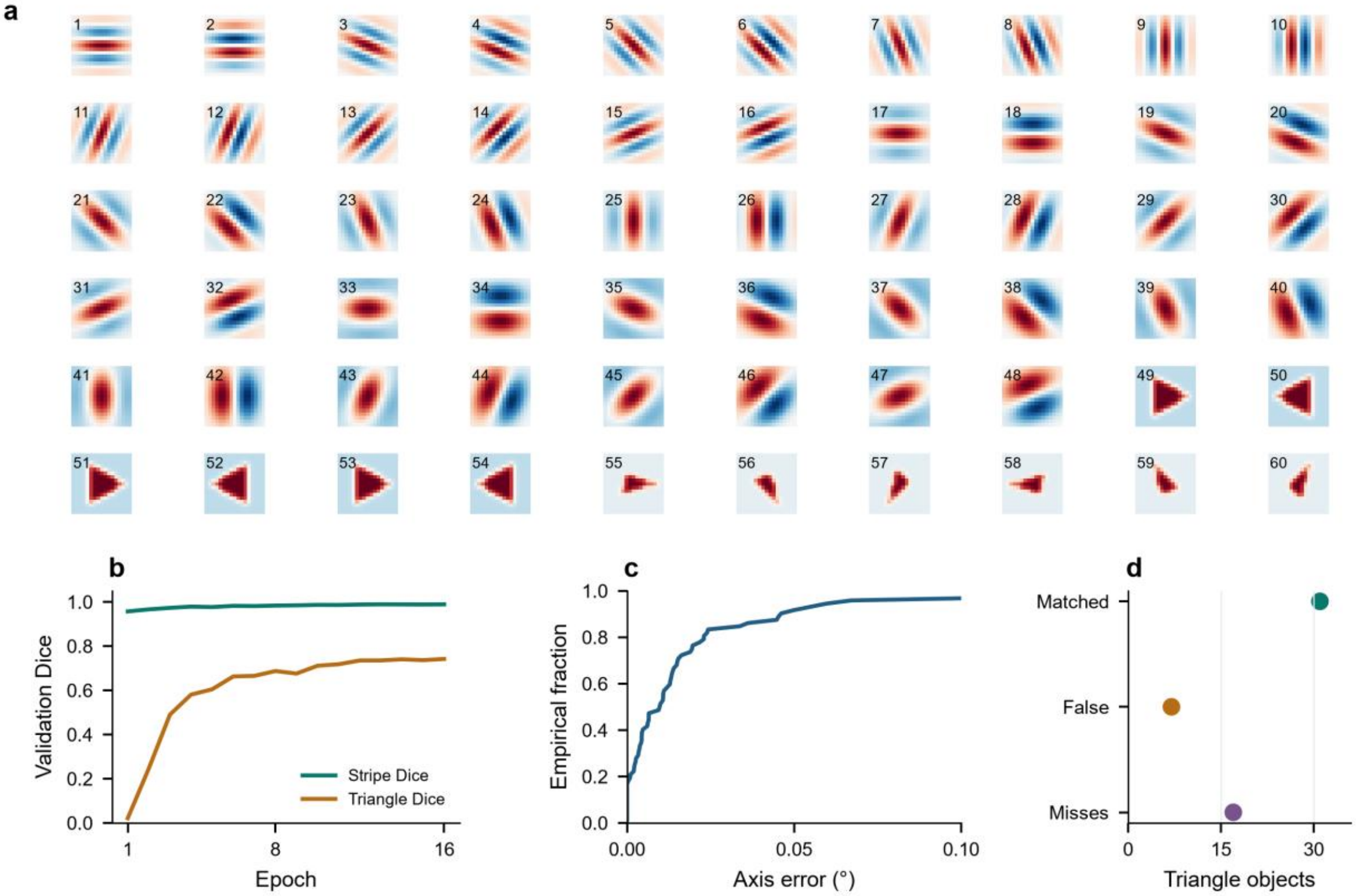

**Figure S6.** PFM amplitude model. (a) Fixed stripe and polygon filters. (b) Validation Dice scores during training. (c) Axial angle errors on 72 calibrated controls. (d) Triangle detection on 96 simulated test scenes. Spectral and contour measurements use the class maps to select candidate regions.

### S3.4 Experimental maps and interpretation

Across the 14 phase scans, the mean absolute difference from the dominant Fourier axis decreased from 11.5° for the rectangle and disk model to 7.0° for the adapted model. The largest remaining difference was 26°. The predicted median positive-band widths in fields A and B of Figure 5 were 295 and 156 nm. Zero crossings of profiles taken normal to the bands gave 246 and 150 nm. These comparisons use the same phase images.

For amplitude images, 64-pixel spectral windows estimate stripe direction and period. Where the native estimate is weak, a second window covering 128 native pixels extends the measurable period. We check the folded profile on opposite halves of the window and require a cross-half coefficient of determination of at least 0.15. This yielded a bright-band width for 67 of 95 primary held-out scans. The width describes amplitude contrast and does not determine the sign of polarization.

We retained complete triangular components with a model score of at least 0.60 and polygon overlap of at least 0.55 by intersection over union. We then checked the contrast across each fitted side. Of 660 proposals, 426 passed all three checks. The fitted vertices determine side lengths, interior angles and centroids. A scan artifact can also produce a sharp edge. Identifying the polarization configuration requires additional measurements.

# S4 Nanoparticle morphology in electron micrographs

## S4.1 Data and calibration

For three CSSAS micrographs we scaled intensities between the 1st and 99th percentiles, resized the long side to 512 pixels and equalized local histograms (64-pixel tiles, clip limit 0.01). Preserving the span between sample centers gives $0.064050865 \times (2{,}047/511) = 0.25658$ nm per pixel in Figure 6.

## S4.2 Filter construction and symmetry

The $33 \times 33$ filters represent eight rectangles (sides 2–30 pixels) and four disks (radii 1.5–15 pixels) with logistic edges of width 0.6 pixel. Each has zero mean and unit $L_1$ norm. The encoder uses 16, 32 and 48 channels with a 64-channel bottleneck. The decoder predicts four class scores, two dimensions scaled by 32 and angular vectors at twice the rectangle angle and four times the square angle.

## S4.3 Training and model evaluation

Each $128 \times 128$ scene contains nine particles with lengths of 14–38 pixels and rectangle aspect ratios of 1.35–3. The training, validation and test sets contain 240, 16 and 24 scenes. With AdamW (learning rate 0.0003, batch size eight), validation loss reached its minimum at epoch 30 (Figure S7).

We matched components of at least eight pixels to simulated particles one-to-one at an intersection over union of at least 0.50. Of 199 predictions, 195 matched one of the 216 test particles and 194 of these had the correct class. On correctly classified matches the mean absolute errors were 1.17 pixels for length, 1.11 pixels for width and 0.151 for aspect ratio. The angular errors were 1.86° for squares and 2.34° for rectangles.

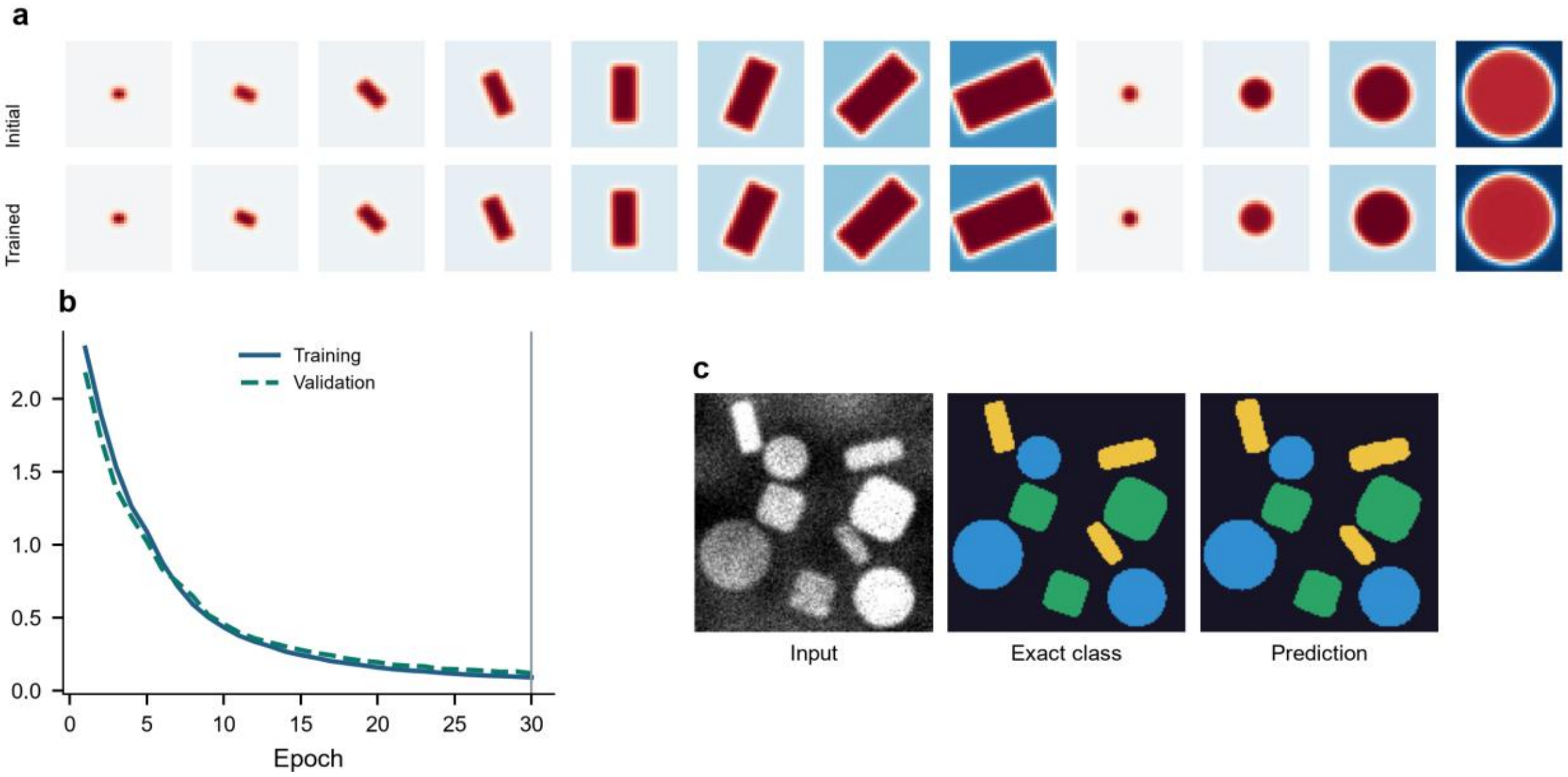

**Figure S7.** Particle shape analysis. (a) Initial and trained filters with a shared intensity scale within each pair. (b) Training and validation losses and selected epoch. (c) Held-out simulated image, reference classes and predictions.

## S4.4 Experimental maps and interpretation

Figure 6 masks dimensions by foreground and angles by class. Independent outlines are needed to assess experimental accuracy. Figure 7 uses the known simulated masks to isolate shape estimation from detection.